\documentclass{aa}
\usepackage{graphicx}
\usepackage{txfonts}

\usepackage{color}
\usepackage{array}
\usepackage{caption}
\usepackage{subcaption}
\usepackage{amsmath,amssymb,amsfonts}
\usepackage{gensymb, footnote}
\usepackage{sidecap}
\usepackage{changepage}
\usepackage{tabu}
\usepackage{rotating}
\usepackage[toc,page]{appendix}
\usepackage{multirow,multicol}
\usepackage[]{hyperref}
\hypersetup{
   colorlinks = true,
   citecolor ={cyan}
}

\usepackage{tablefootnote}
\usepackage{threeparttable}
\usepackage{upgreek}

\usepackage{stfloats}
\usepackage{placeins}

\usepackage{makecell}

\usepackage{booktabs}
\usepackage{longtable}
\usepackage{pdflscape}

\date{March 2023}
\newcommand{\Modot}{M_{\odot}}
\newcommand{\MSun}{M$_{\odot}$}

\newcommand{\msun}{M$_{\odot}$}

\newcommand{\kms}{km\,s$^{-1}$}

\newcommand{\Eqref}{Eq.\,\eqref}

\newcommand{\Gaia}{\textit{Gaia}}
\newcommand{\Gaias}{\textit{Gaia}\space}

\begin{document}

   \title{A \Gaias DR4 catalogue of candidate OB + black hole binaries}

   \author{S. Janssens \inst{\ref{inst:kul} \corrauth{soetkin.janssens@kuleuven.be} } 
            \and H. Sana\inst{\ref{inst:kul},\ref{inst:lgi}}
            \and J. Vrancken\inst{\ref{inst:kul}}
            \and K. Deshmukh\inst{\ref{inst:kul},\ref{inst:lgi}}
            \and B. Ludwig\inst{\ref{inst:kul},\ref{inst:lgi}}
            \and D. Pauli\inst{\ref{inst:kul}}
            \and D. Tak\'acs\inst{\ref{inst:kul}}
            \and L. Mahy\inst{\ref{inst:rob}}
            \and V. Varga\inst{\ref{inst:kul}}
          }
    \institute{
    {Institute of Astronomy, KU Leuven, Celestijnenlaan 200D, 3001 Leuven, Belgium\label{inst:kul}}
    \and Leuven Gravity Institute, KU Leuven, Celestijnenlaan 200D, 3001 Leuven, Belgium\label{inst:lgi}
    \and Royal Observatory of Belgium, Avenue Circulaire/Ringlaan 3, B-1180 Brussels, Belgium\label{inst:rob} 
              }    

   \date{Received ??? / Accepted ???}

% \abstract{}{}{}{}{} 
% 5 {} token are mandatory
 
  \abstract
  % context heading (optional)
  % {} leave it empty if necessary  
   {Single degenerate massive binaries formed by an OB star and a black hole (BH) are corner stone systems to constrain uncertain binary interaction and core-collapse physics, and anchor  evolution computations of massive binaries on their way to gravitational wave mergers. Yet very few such system have been reliably identified so far. 
%   In the new \Gaias DR4 data release, epoch astrometric solutions of all sources have become publicly available. From these astrometric data we can search for dormant black holes, potential progenitors of gravitational-wave sources if orbiting around massive stars.
   }
  % aims heading (mandatory)
   {
   Using the 4th Gaia data release (DR4), we aim to create a list of candidate astrometric OB + BH systems among a known sample of massive stars.
    }
  % methods heading (mandatory)
   {
   We fit the epoch astrometric data of the massive star sources in the Third Alma Luminous Star catalogue (ALS III) with the fitting tool {\tt combofit}. We filter out sources for which the fitted orbital period is within 1\%\ of the published \Gaias harmonics periods. Then, using the astrometric mass-ratio function, we establish a list of high-probability black-hole candidates. For these targets, we obtain radial velocities from the \Gaias RVS spectra and complementary ground-based spectroscopic data to verify our astrometric solutions. We also used \Gaias $G$-band and TESS light curves to look for eclipses.
   }
  % results heading (mandatory)
   {
   Out of the $\sim$14\,000 massive sources in the ALS III, we obtained an unfiltered list of 67 sources which have a probability $>0.95$ of having a dark companion when assuming the primary is a main-sequence star. Among these, we found five sources with known luminous companions. We also rejected sources with orbital periods $P\leq55$\,d based on the inability to confirm these orbits with radial-velocity data. Further vetting based on spectral types and physicality of the mass functions resulted in a list of 23 OB+BH candidates that deserve further characterisation. 
   }
  % conclusions heading (optional), leave it empty if necessary 
   { 
    Among the sources which are non-supergiants and non-short-period (i.e. $P>55$\,d), we have an acceptance rate of $\sim$70\%. This is remarkably close to the expected 20-30\%\ contamination rate by double main-sequence binaries and binaries with a stripped star.  We also discuss the period, eccentricity, and mass-ratio distributions of the surviving candidates and qualitatively compare them to earlier predictions. We highlight the need for further in-depth analysis to validate or reject these 23 OB+BH candidates. Only then will we be able to use these constraints to help understand how BHs form.
   }


   \maketitle
\nolinenumbers
\section{Introduction}

Stellar-mass black holes (BHs) are the end-of-life products of massive stars with birth mass larger than $\sim20~\mathrm{M_\odot}$ \citep{Fryer1999,Woosley2002}. More recent models suggest that a combination of rotation and wind physics may create islands of explodability, so that not all stars above a simple mass threshold  would produce a BH \citep{2018Sukhbold}. In addition, binary interaction physics may dramatically re-shape the initial-to-final mass relation of massive stars, resulting in a bimodal distribution of the BH masses \citep{Schneider2023,2025Laplace}. Aside from stellar physics considerations, gravitational-wave (GW) detections have demonstrated beyond any doubt the existence of BH binaries \citep{2026GWTC5}. The evolutionary pathways to produce these pairs are heavily debated, with two main mechanisms being structured: the isolated binary channel \citep{2016Belczynski} and the dynamical capture channel \citep{2016Rodriguez}. These channels are not mutually exclusive and both may occur in nature; their relative efficiency is however uncertain and depends on the detailed ingredients of either channel. 

The isolated binary channel invokes an initial pair of massive stars where the stars will interact (at least) twice \citep{2016Belczynski}. The first interaction occurs through stable mass-transfer where the more massive star loses its envelope to its less massive companion, widening the system and producing a stripped star and a (potentially rapidly rotating) O-type companion. The core-collapse of the stripped star will produce the first compact object (CO) needed. A second interaction tightens the orbit, either through a common-envelope phase with ejection of the envelope \citep{Ivanova2013} or another phase of conservative mass transfer \citep{Picco_et_al_2024,Klencki_et_al_2026}. This results in a binary consisting of a stripped star and a CO. The core-collapse of the stripped star produces the second BH. If the BH + BH binary is tight enough (typically $P\lesssim5$~d), GW emission will tighten the orbit further and the objects will merge on a Hubble time scale. While the overall picture is clear, the survival of the system from birth to the formation of a BH + BH binary is paved by dramatic events, including two phases of interactions, and two core-collapses (with or without mass ejection and kicks), of which the physics is still uncertain and largely parametrized in rapid evolution models.

In this context, observational constraints at various phases along the binary evolution channels are crucial to calibrate its uncertain physics. While constraints on the initial birth distributions have dramatically increased in the last decades \citep{Sana_2012,2013Sana, 2014Kobulnicky, 2025Sana}, the properties of interaction products are only beginning to be characterized through the study of individual systems \citep[e.g. LB-1,][]{Shenar_et_al_2020,2021El-Badry} or dedicated searches \citep{2023Drout}. The first detections of stripped star + CO are even being reported \citep{2026Ludwig,2026Blomberg}. 

In this context, the BH + OB phase is particularly important. These systems represent a quiet phase in between the collapse of the initially most massive star and the X-ray binary phase. Given the short life-time of OB stars, their orbital properties contain pristine records of the core-collapse physics, including mass-loss and kicks that have left their imprints on the eccentricity of the systems \citep{2023Banagiri,2025Willcox}. In addition, proper distributions of the properties of OB + BH systems can be used as calibrated anchors to stellar evolution models predicting the properties of GW events from the isolated binary channel, alleviating part of the uncertainties due to the first mass-transfer and core-collapse phases.

Because of their importance, systematic spectroscopic searches have hunted for representative cases in our Milky Way and its neighborhood, with first robust detections of two OB + BH systems by \citet{Mahy_et_al_2022} and \citet{Shenar_et_al_2022_BH}, and half a dozen additional (candidate) detections \citep{2022bShenar,2023Banyard,2026Deshmukh}. While these studies were crucial steps in validating the plausibility of direct and fall-back collapse scenarios, and of the isolated binary evolution channel overall, spectroscopic searches are limited by the difficulties to avoid interlopers and BH impostors that produce similar spectroscopic signal as genuine BH +OB systems \citep[e.g.][]{Abdul-masih_2020,Bodensteiner_et_al_2020, frost2024,El-badry_et_al_2022_BHimposters, El-badry_et_al_2022_anotherlightcurve}.

In DR3, only a small fraction of the stars in the full \Gaias catalogue had published astrometric binary solutions. In DR4, this fraction has become much larger, and these solutions are accompanied by a catalogue of dormant BH candidate systems drawn from the two-body NSS tables \citep{GaiaCollaboration2026bh}. Entries into that catalogue require an unseen companion above 2 M$_\odot$ \citep[Sect. 2.1 in][]{GaiaCollaboration2026bh} and, for a secure candidate, a companion at least twice as massive as the luminous star. Both choices weigh against a massive primary, where a dark companion of several solar masses can be too massive to hide as a luminous star and still fail either thresholds. As a consequence, one cannot yet decide whether the absence of GW progenitors in the DR4 analysis published so far results from a selection function disfavouring the detection of these systems or a true absence of these systems in the Milky-Way environment.

The individual epoch astrometry released in DR4 \citep{Brown2026} offers the opportunity to revisit these questions. In this paper we use selection criteria appropriate for the identification of candidate double CO progenitors, meaning (candidate) BH binaries where the luminous companion is a star massive enough to undergo core-collapse. The initial sample and the data are presented in Sect. \ref{sec_data}. The astrometric analysis and high-probability dark companion candidate selection are explained in Sects. \ref{s:astrometric_solutions} and \ref{sec_AMRF_candidate_selection}. Section \ref{sec_complementary_analysis} presents the analysis of the additional data available for our candidates, followed by a a vetting in Sect. \ref{sec_vetting_validation}. We end with a discussion and conclusion in Sect. \ref{sec_discussion}, where we present our final list of BH candidates, filtered against biases, unphysical solutions, and known luminous companions.

\section{Target list \& data}\label{sec_data}

\subsection{Target catalogue}
All sources used in this work were obtained from the Third Alma Luminous Star catalogue \citep[ALS III,][]{Gonzalez_et_al_2025}. It is a comprehensive catalogue of massive stars in the Milky Way of which all targets are also observed with \Gaia.
The ALS III catalogue contains about 20\,000 sources, which are classified into different categories. 
Of interest in this manuscript are those classified as massive stars. These are flagged with `M' \citep[see][for more details on the classifications]{Gonzalez_et_al_2025}. 
There are 14\,273 such sources.
We expanded our list of sources with the intermediate-mass stars in ALS III, which are indicated with `I'. This resulted in an additional 1~662 intermediate-mass stars.
Using the \texttt{gaiadr4.dr3\_neighbourhood} overview our \Gaias DR3 source IDs are crossmatched with those from \Gaias DR4. 
The angular resolution of \Gaias DR4 \citep[$\sim$0.2--0.4\,arcsec;][]{Brown2026} has significantly improved compared to \Gaias DR3 \citep[$\sim$0.7\,arcsec][]{GaiaDR3_Summary} due to the longer baseline and improvements in the deblending analysis \citep{GaiaDR4_ResolvedPairs}. Therefore, some sources which appeared as one source in DR3 could now have neighbouring sources. When multiple targets were returned in the crossmatch, the brightest source was selected. This is justified since our sample consists only of massive stars that are way brighter than the brightness limit from \Gaias DR3.

\subsection{Gaia astrometry}
For every star in the ALS III catalogue, we retrieved the \Gaias epoch astrometry \citep[see][for more details]{Hernandez2026}. Since we used the bulk download of the data, the sources for which epoch astrometry was available was limited by $G\lesssim16$ mag.

The along-scan epoch astrometry is read one field-of-view transit at a time, consisting of 9 individual CCD measurements (excluding the sky-mapper measurement). For each CCD we keep the along-scan centroid \(w\) and its uncertainty, the scan angle, the along-scan parallax factor, and the observation time. The positions are referred to the tangent-plane origin $(\alpha_0, \delta_0)$. Non-finite values are dropped, together with the few centroids that have $|w| > 10^{6}\,\mathrm{mas}$.

\subsection{Spectroscopy}

\paragraph{\Gaias RVS spectra}
We retrieved the \Gaias RVS spectra \citep{Blomme2026}, covering a wavelength range of 846-870~nm. They are limited to stars with $G<14$\,mag and are unavailable for stars which are too bright ($G\approx3.5$\,mag). 

\paragraph{Ground-based archival spectroscopy}
We also assembled archival spectroscopic data from two public sources: (i) the ESO Science Archive for observations taken with the FEROS, HARPS, UVES, GIRAFFE, ESPRESSO, or X-Shooter instruments at ESO telescopes, and (ii) the HERMES Archive for observations taken with the HERMES spectrograph at the Mercator telescope \citep{2026Winckel}.  

\begin{figure*}
\centering
\includegraphics[width=.49\textwidth]{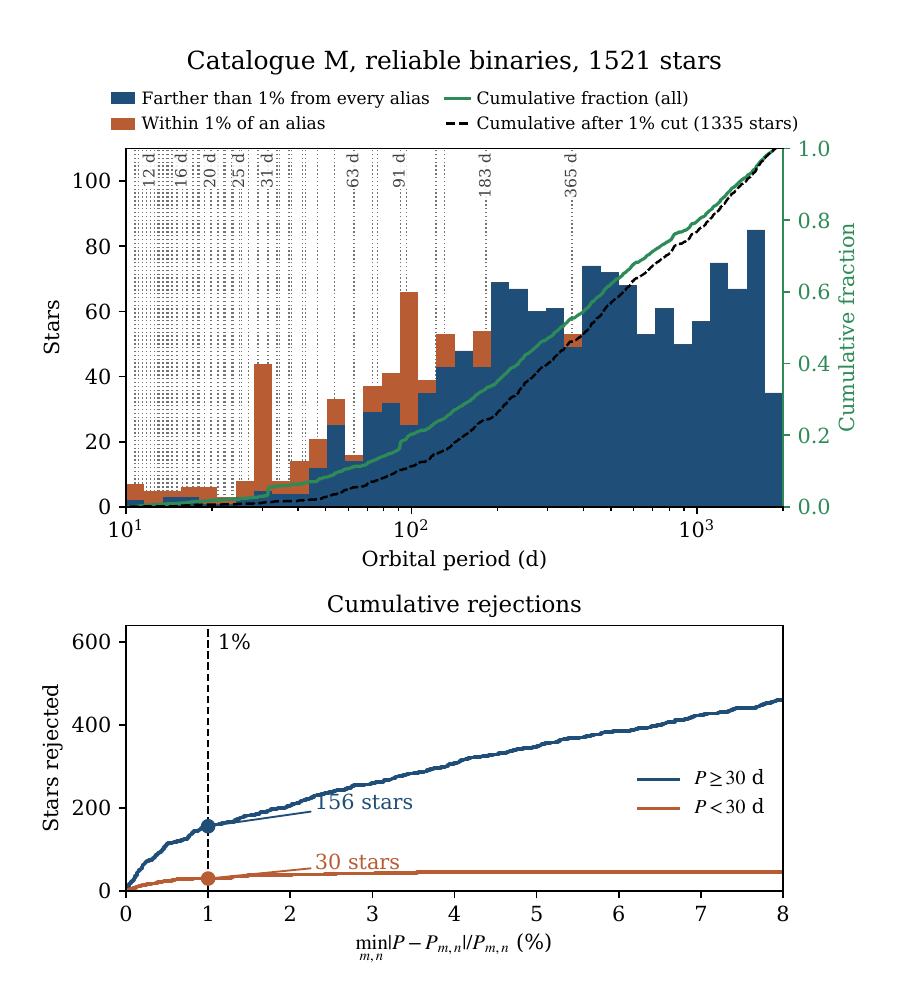}
\includegraphics[width=.49\textwidth]{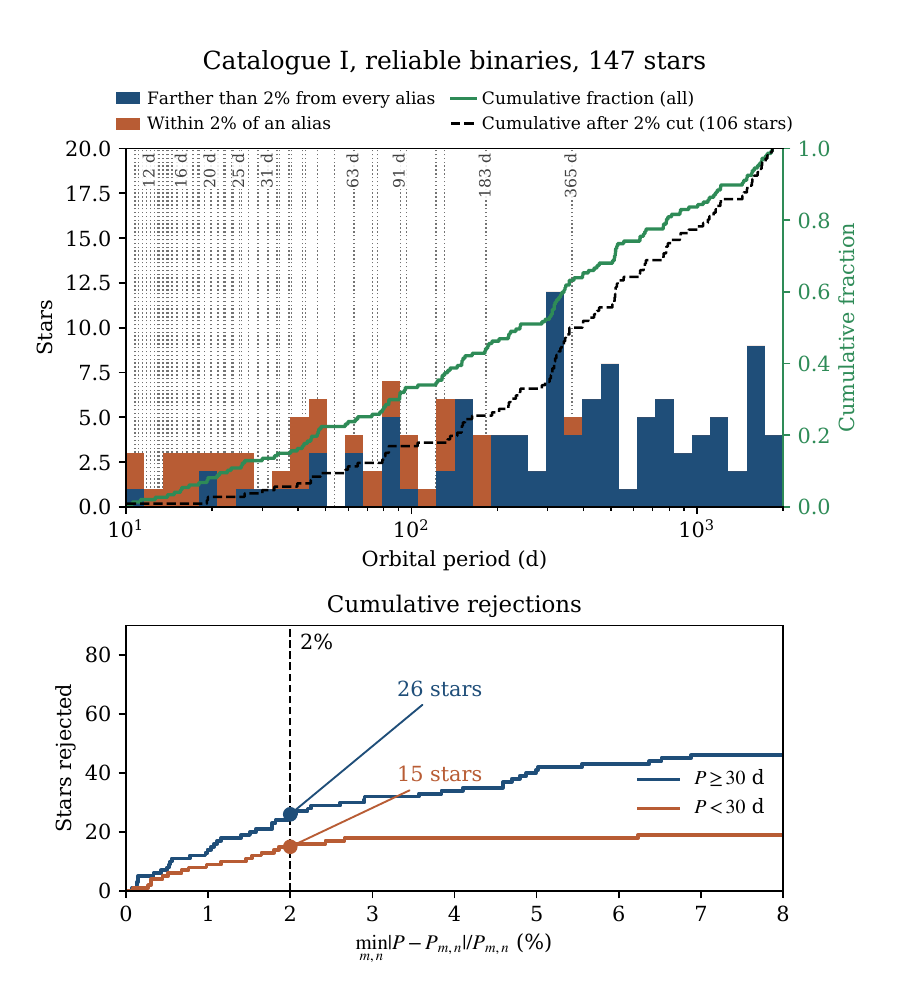}
\caption{Distribution of Gaia astrometric periods $P_\mathrm{Gaia}$ for the  massive ('M', left panel) and intermediate-mass ('I', right panel) objects with {\tt combofit} astrometric orbits in the ALS III  catalogue.
{\it The upper panels} show the period distributions.
Grey-dotted lines mark aliases $P_{m,n}$ of the Gaia scanning law. The solid-green green  and dashed-black curves  give the cumulative distributions before and after the alias-distance cut.
{\it The lower panels} show the cumulative number of solutions with orbital period $P$ lying within a given fractional distance $|P-P_{m,n}|/P_{m,n}$ of the nearest alias. The locations of the  knees in the rejection curves are used to adopt a distance-to-the-nearest-alias rejection threshold of $1$\%\ and 2\%\ for the massive and intermediate-mass samples, respectively.}
\label{fig:alias}
\end{figure*}

\subsection{Photometry}

\paragraph{\Gaias AF photometry}
We built \Gaias $G$-band light curves from the nine astrometric-field (AF) CCD measurements of each transit. An AF CCD is retained when \texttt{phot\_ccd\_proc\_flags} $= 0$ and the flux is finite and positive. We used the median flux with a 5$\sigma$ clipping of individual CCDs and required at least four good CCDs per transit. The transit flux is the error-weighted mean of those CCDs. Its uncertainty is the larger of the formal uncertainty and the scatter between the CCDs divided by $\sqrt{N}$. 

\paragraph{TESS photometry}
We used the SPOC \citep{jenkins2016spoc}, TESS-SPOC \citep{Caldwell_et_al_2020_TESS-SPOC} and QLP \citep{Huang_et_al_2020_a_TESS-QLP-I} light curves, retrieved with \texttt{lightkurve} \citep{Lightkurve2018}, binned to 30\,min and normalised per sector. Only the TESS Input Catalog (TIC) entry at the \Gaias position is analysed. Duplicate TIC entries within $0.5''$ are merged, and neighbouring sources (within $10''$), together with the SPOC crowding metric \texttt{CROWDSAP}, are recorded as a measure of contamination.

\section{Astrometric orbital solutions} \label{s:astrometric_solutions}

\subsection{Orbital fitting of the astrometry}
Binary detection and characterisation in this sample are based on the \textit{Gaia} DR4 epoch astrometry \citep{gaiacollaboration_gaia_2016,Brown2026}.
The epoch astrometric measurements were modelled with \texttt{combofit}\footnote{\url{http://www.github.com/hsana}}, a COMbined Binary Orbit FItting Tool which can fit astrometric models with 5, 7, 9, or 12 free parameters using the equations described in \citep{el-badryGenerativeModelGaia2024} as well as Keplerian orbits with a variety of input data types. 

For stars in our sample, we fitted two models to every source: the 5-parameter model of a single star and the 7-parameter acceleration model.
The 9-parameter model is only attempted when the acceleration model is strongly preferred over the single-star model, which we define as a decrease in the Bayesian information criterion of more than 10 \citep[BIC;][]{schwarz_estimating_1978}.
In addition, a full 12-parameter orbital model is fitted to all sources, independent of the outcome of the previous steps.
Comparing the BIC values of all fitted models then identifies the preferred solution, so that the same procedure both flags binary candidates and provides their orbital parameters, including the parallax $\varpi$, the orbital period $P_\mathrm{Gaia}$, and $a_0$ the photocentre semi-major axis.

\subsection{Astrometric selection}\label{subsec_astrometric_cuts}
A source is only retained as an astrometric binary when the 12-parameter orbit yields the lowest BIC and the resulting solution also satisfies three quality requirements: (i) the eccentricity must not exceed 0.95, (ii) the orbital period must be smaller than the total time span covered by \textit{Gaia} DR4, (iii) and the relative period uncertainty $\Delta P_{\mathrm{orb}}/P_{\mathrm{orb}}$ must be at most 20\%. The eccentricity limit is imposed because, for the most eccentric orbits, the fit pushes against the upper bound of the eccentricity prior. The astrometric approach adopted here is sensitive to orbital periods of 10 days and longer. 

We also request that $\alpha_0/\sigma_{\alpha_0}>5$ and $\varpi/\sigma_{\varpi}>5$. Finally, we also filtered out solutions matching the alias periods $P_{m,n}$ of the Gaia scanning law. We used eq.~(3) of \cite{holl2023}
\begin{equation}\label{eq_harmonics}
 P_{m,n}/\mathrm{day}=365.25/(5.8m+n),   
 \end{equation}
with $m=0,\ldots,5$ and $n=-3,\ldots,5$) and where 5.8~yr$^{-1}$ is the \Gaias precession cycle. To filter out possible spurious periods, a solution is rejected when $|P-P_{m,n}|/P_{m,n}\le 1\%$ for massive objects and $\le 2$\%\ for intermediate-mass ones. The thresholds of 1 and 2\%\ are chosen to correspond to the knee in the rejection curve displayed in Fig.~\ref{fig:alias}. These potential spurious solutions will require further investigation to confidently establish or reject their binary nature. The alias filtering downselected 1336 massive and 106 intermediate-mass binaries. The final number of sources which has an accepted binary orbital solution with \texttt{combofit} is listed in Table \ref{tab_nss-crossmatch}.% We discuss the impact of this selection in Sect. \ref{subsec_impact_vetting}

% \subsection{Overview?} --$>$ Soetkin

\begin{figure}
    \centering
    \includegraphics[width=\linewidth]{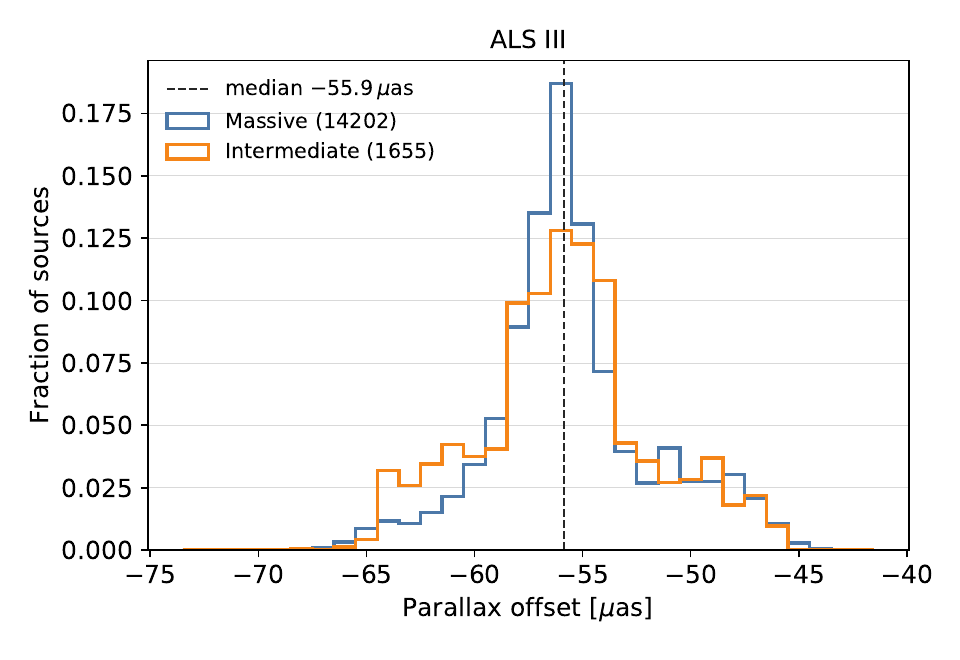}
    \caption{Parallax offsets of the ALS~III sources for the massive (blue) and intermediate (orange) samples.}
    \label{fig_parallax_offset}
\end{figure}

\subsection{Parallax correction}
The parallaxes obtained from the astrometric data need to be corrected for a zero-point offset. The correction applied is the one used for the astrometric mass function in the dormant-black-hole catalogue \citep[Eq.~1 in][]{GaiaCollaboration2026bh}. The bias itself is the tentative single-star recipe of \citet{Lindegren_et_al_2026}, and \citet{Fabricius_et_al_2026} find that the same correction also improves the parallaxes of astrometric binaries \citep[see also][]{Nagarajan_El-Badry_2024}.

The corrected parallax is
\begin{equation}
\varpi_{\rm corr} = \varpi - \texttt{tentative\_parallax\_bias}.
\end{equation}
The published bias\footnote{A column of \texttt{gaiadr4.gaia\_source}.} for our stars is negative, about $-50\,\mu\mathrm{as}$, so $\varpi_{\rm corr}$ is larger than the fitted parallax. \citet{Lindegren_et_al_2026} quote a formal uncertainty of $2\,\mu\mathrm{as}$ and a systematic uncertainty of about $5\,\mu\mathrm{as}$ on the bias. Following \citet{GaiaCollaboration2026bh}, $7\,\mu\mathrm{as}$ is added in quadrature to the parallax uncertainty. If \Gaias leaves \texttt{tentative\_parallax\_bias} empty, which happens when the colour required by the recipe is missing, the fitted parallax is kept. The parallax offsets are shown in Fig. \ref{fig_parallax_offset}.

The bias is not subtracted in \texttt{gaiadr4.nss\_two\_body\_orbit} or \texttt{gaiadr4.nss\_two\_body\_orbit\_supp}. The BH table \texttt{gaiadr4.bh\_two\_body\_orbit} copies the bias for convenience, but the parallaxes stored with the orbits remain uncorrected. In our tables, the parallax column is always the corrected value $\varpi_{\text{corr}}$.

\subsection{Comparison to \Gaias NSS solutions}
\begin{figure*}
    \centering
    \includegraphics[width=\linewidth]{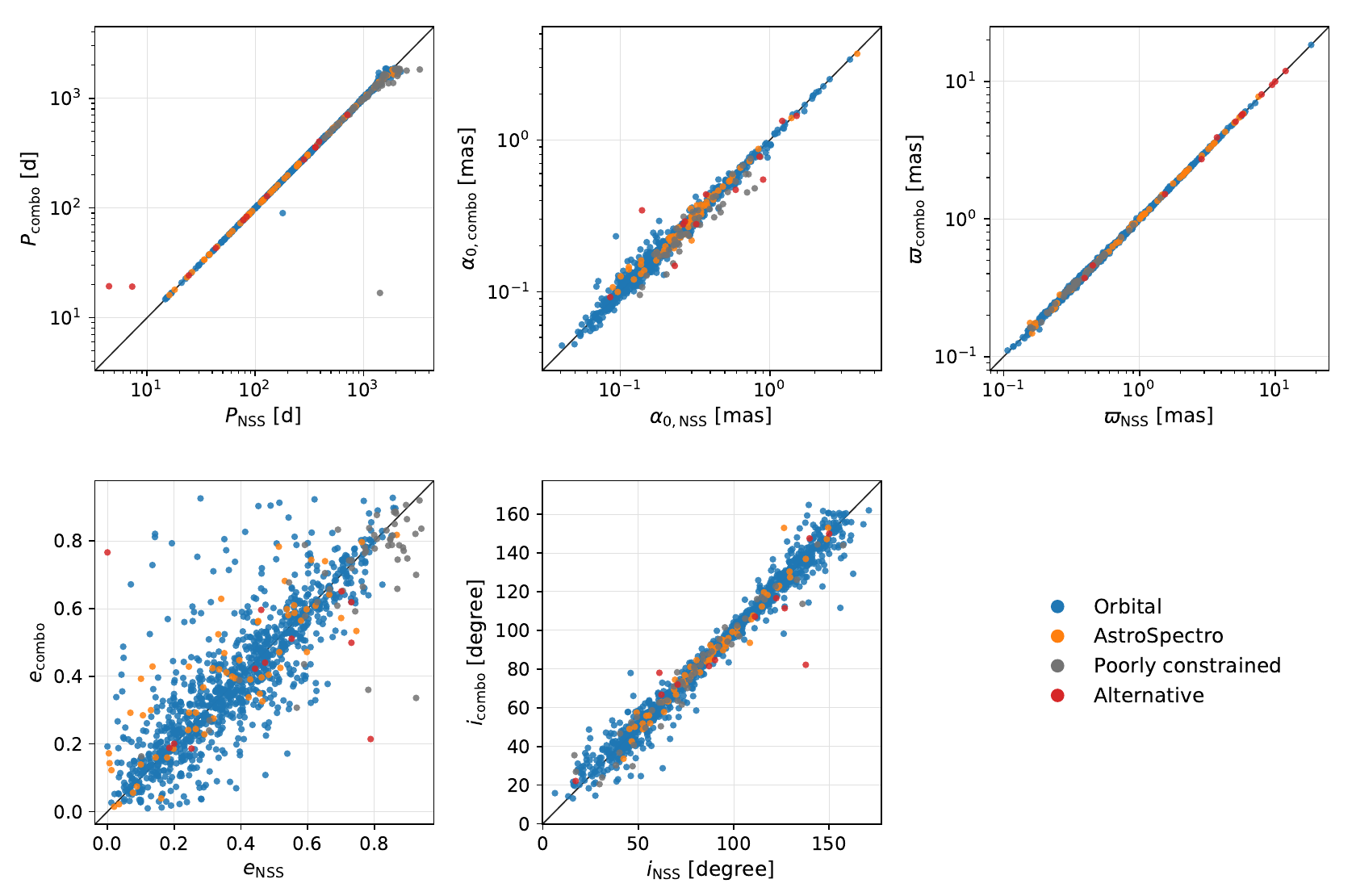}
    \caption{Comparison of the astrometric solutions obtained in this work (underscore `combo') with the solutions published in the NSS two-body-orbit table (underscore `NSS'). Different colors indicate different NSS solution types.}
    \label{fig_nss_comparison_full_catalogue}
\end{figure*}

Figure \ref{fig_nss_comparison_full_catalogue} compares our fitted orbital solution to those published in the NSS tables as astrometric binary solutions \citep[\texttt{Orbital}, \texttt{OrbitalPoorlyConstrained}, \texttt{OrbitalAlternative};][]{Arenou2026} and also those which fitted both astrometry and spectroscopy \citep[\texttt{AstroSpectroSB1};][]{Damerdji2026sb1}. In general, orbital periods (top-left panel) are well retrieved, as are the parallaxes (top-right panel).

Eccentricities (bottom-left panel) between both solutions deviate more significantly. This discrepancy originates mostly from systems with orbital periods significantly longer than the \Gaias DR4 baseline, resulting in poorly constrained fits.

The number of ALS~III sources with astrometric NSS solutions is listed in Table \ref{tab_nss-crossmatch}. In total, we have 331 massive and 19 intermediate-mass sources with an additional astrometric solution, while we rejected 483 and 113 massive and intermediate solutions, respectively.

\begin{table}
\centering
\caption{Cross-match of the sources with the Gaia DR4 NSS astrometric two-body solutions (\texttt{Orbital}, \texttt{AstroSpectro}, \texttt{OrbitalAlternative}, and \texttt{OrbitalPoorlyConstrained}).}
\label{tab_nss-crossmatch}
\begin{tabular}{l|ccc}
\hline
\hline
 & Massive & Intermediate \\
\hline
ALS III sources & 14\,263 & 1657\\
\texttt{combofit} solution & 1335 & 106\\
ALS III in NSS & 1456 & 199 \\
\quad Accepted as orbit$^{*}$ & 973 & 86 \\
\quad Rejected as orbit$^{**}$ & 483 & 113\\
Not in NSS$^{***}$ & 331 & 19\\
\hline
\end{tabular}
        \flushleft
    \begin{tablenotes}
      \small
      \item \textbf{Notes.}
      $^{*}$ Astrometric NSS solution and an accepted \texttt{combofit} solution.\\
      $^{**}$ Astrometric NSS solution but no accepted \texttt{combofit} solution.\\
      $^{***}$ Accepted \texttt{combofit} solutions that are absent from the NSS tables. A further 31 massive sources and 1 intermediate source have an accepted \texttt{combofit} solution and an NSS entry that is not an astrometric orbit (SB1, eclipsing, or VIMO).
    \end{tablenotes}
\end{table}

\section{Candidate selection process}\label{sec_AMRF_candidate_selection}

\subsection{The astrometric mass-ratio function}
To select BH candidates from the astrometric binaries, we used the astrometric mass-ratio function \citep[AMRF;][]{Shahaf_2019}. The AMRF is defined as 
\begin{equation}\label{eq_AMRF_general_binary}
    \mathcal{A} = \frac{\alpha_0}{\varpi} \left( \frac{M_1}{M_{\odot}} \right)^{-1/3} \left( \frac{P}{\text{yr}} \right)^{-2/3} = \frac{q}{(1+q)^{2/3}} \left( 1- \frac{S(1+q)}{q(1+S)}\right),
\end{equation}
where $\alpha_0$ is the semi-major axis of the photo-centre orbit, $q = M_2/M_1$ is the current mass ratio of the secondary (least luminous) to the primary (most luminous) star. The intensity ratio $S = I_2/I_1$ in the $G$ band can be determined using the $G$-band intensity relation of a star ($I_G \propto 10^{-0.4M_G}$), such that $S_G(M_1, M_2) = 10^{-0.4\Delta M_G}$.

The right-hand side of \Eqref{eq_AMRF_general_binary} is the theoretical AMRF, whereas the expression with $\alpha$ is the observational AMRF, or $\mathcal{A}$. Theoretical AMRF curves can be determined using (theoretical) mass-magnitude relations. A system of the same type for which the theoretical AMRF curve is calculated (e.g. main-sequence binary) can, in principle, not have $\mathcal{A}$ above this curve. Based on this principle we can divide astrometric binaries into different categories.

\begin{figure}
    \centering
    \includegraphics[width=\linewidth]{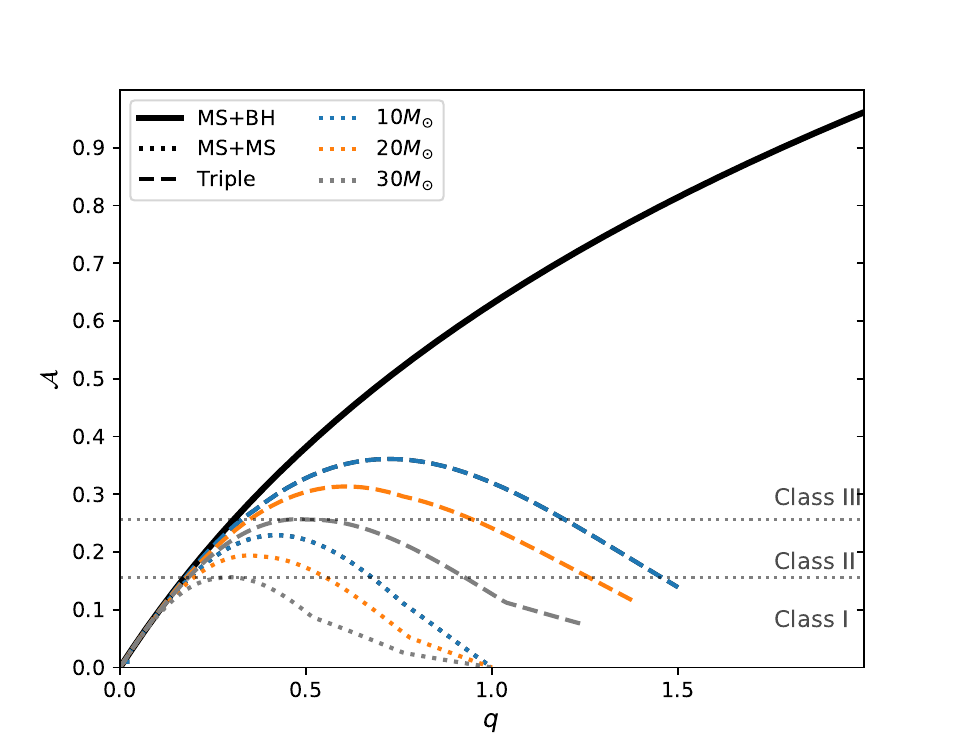}
    \caption{Theoretical AMRF curves for three different primary masses (different colors). The solid, dotted, and dashed lines are for single-degenerate binaries, double main-sequence binaries, and triple systems. Class I, II, and III boundaries are indicated for a 30\,$\Modot$ primary. Figure taken from \citet{Janssens_et_al_2022}.}
    \label{fig_AMRF_empty}
\end{figure}

Figure \ref{fig_AMRF_empty} shows theoretical AMRF curves for double main-sequence binaries and triple systems (where the orbit of the tertiary is detected), as well for single-degenerate systems using the mass-magnitude relations derived in \citet{Janssens_et_al_2022}. A binary is classified as single-degenerate when the observational AMRF is larger than the maximum of the triple curve for the corresponding primary mass, or $\mathcal{A} > \text{AMRF}_{\text{triple,max}}$, indicated for a 30$\Modot$ primary. 

Three out of four parameters in Eq. (\ref{eq_AMRF_general_binary}) are measured by the astrometric orbital solution. Only the mass of the primary stars cannot be obtained form this data. Masses of stars are often estimated from spectral model fitting. However, for most of the targets in the ALS III this information is currently lacking.

Therefore, instead of using an estimated mass, we investigate what the AMRF values would be in case of a fixed mass. We explore three masses: 10\,$M_{\odot}$, 20\,$M_{\odot}$, and 30\,$M_{\odot}$. As shown in \citet{Janssens_et_al_2023} and Janssens et al. (in prep.), obtaining a Class III classification in the massive-star regime does not depend on the estimated mass of the primary\footnote{This would, however, affect the estimated mass of the BH.}.

For massive stars, which is the focus of this work, the mass-ratio for white-dwarf (WD) and neutron-star (NS) systems is too low, such that the Class III classification is only sensitive to BHs. The minimum detectable mass of the BH goes up with increasing primary mass. In contrast, for low-mass primaries, this method identified thousands of WDs next to low-mass companions in DR3 \citep{Shahaf_et_al_2024}. Furthermore, systems like \Gaias BH1 \citep{El-badry_et_al_BH1} and \Gaias NS1 \citep{El-Badry_et_al_2024_NS1} were correctly selected to be candidates of hosting a compact object\footnote{Note that \Gaias NS1 was originally thought to host a BH based on the mass of luminous star \citep{Shahaf_et_al_2023}, but a recalibration of the luminous-star mass classified the system as hosting a NS \citep{El-Badry_et_al_2024_NS1}.}.  

\subsection{Class III classification criterion}\label{subsec_classIII_criterion}

\subsubsection*{AMRF probabilities}
For each system, we calculate the probability that $\mathcal{A}>\text{AMRF}_{\text{triple,max}}$ by performing a Monte-Carlo simulation. From the astrometric orbital solutions, we draw $n$ samples of $P$, $\alpha_0$, and $\varpi$, assuming a normal distribution for the uncertainties on the fitted parameters. For each draw $i$, we calculate $\mathcal{A}_i$ and list it as a `hit' when it satisfies $\mathcal{A}_i>\text{AMRF}_{\text{triple,max}}$. The probability of the system being a Class III system is then defined as the number of hits $k$ divided by $n$, $k/n$.

The error on the probability is defined by $\sqrt{k(n-k)/n^3}$, which corresponds to a 1-$\sigma$ uncertainty. Alternatively, when no ($k=0$) or all ($k=n$) draws are a hit, we used $3/n$ as a value indicating a 95\% confidence interval.

\begin{figure*}
    \centering
    \includegraphics[trim= 0 0 70 22,clip,width=\linewidth]{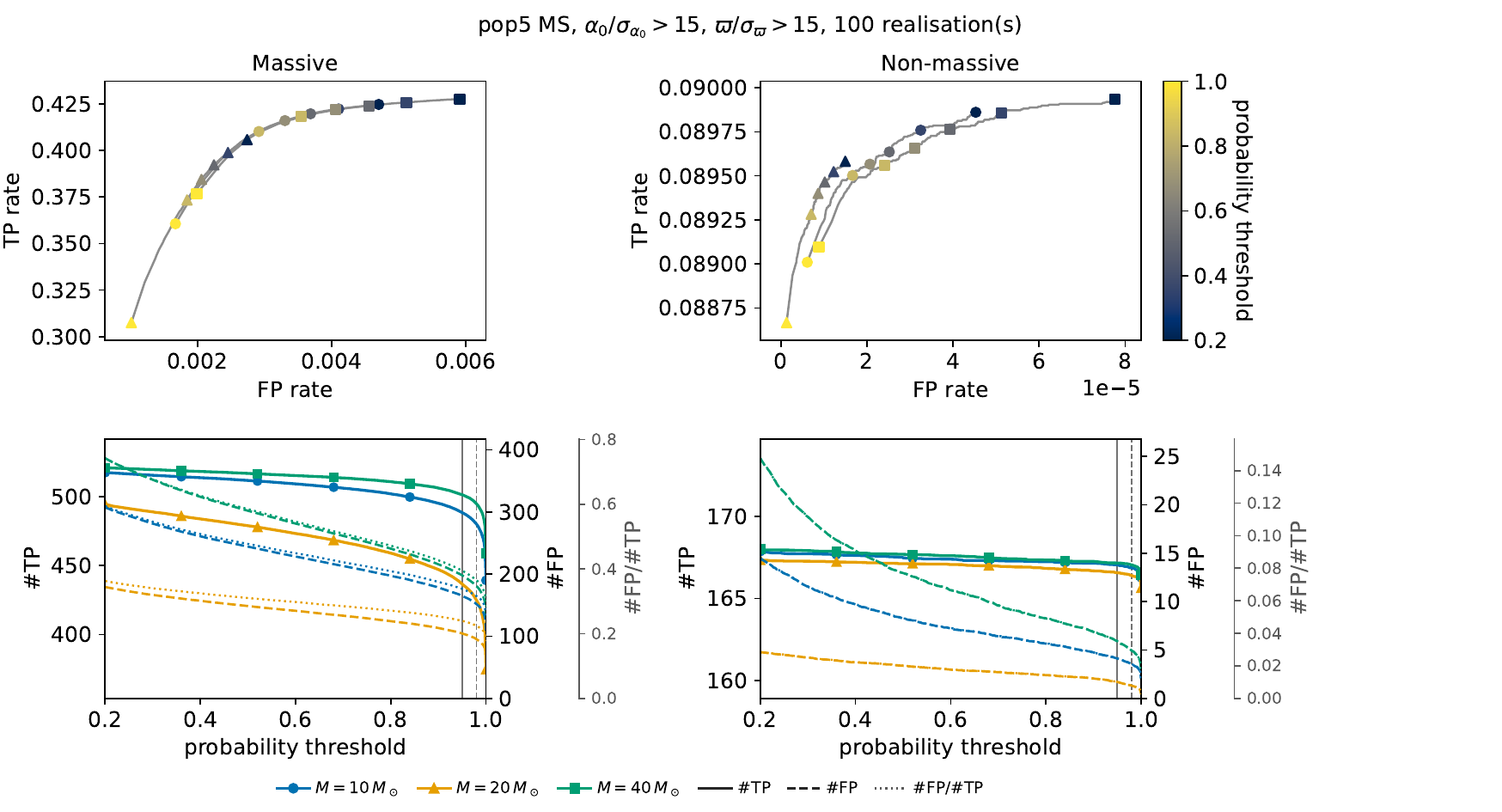}
    \caption{\emph{Top panel:} The fraction of true positives (TP rate; the fraction of correctly identified BHs in the full population of BHs) as a function of the fraction of FPs (FP rate; the fraction of Class III identified stripped and double main-sequence systems in their respective full underlying population), or the ROC curves. The probability cut-off for Class III identification is shown on the colorbar. Different symbols indicate different assumed fixed masses for the primaries. \emph{Bottom panel:} Number of Class III BHs (FPs) on the left (right) axis as a function of Class III probability cut-off marked with a solid (dashed) curve. The numbers originate from a statistically large synthetic population and thus do not represent the numbers of expected detections in the ALS III. The additional axis on the right of the bottom panels shows the ratio of the number of Class III FPs to BHs with a dotted line. The vertical lines indicate a 0.98 (dashed) and 0.95 (solid) cut. First and second column are for massive and intermediate-mass systems, respectively.}
    \label{fig_ROC_probs}
\end{figure*}

\subsubsection*{The probability cut-off}
There could be contamination of double main-sequence binaries in the Class III population (Janssens et al. in prep.). Therefore, we used the same set of simulations as those used in Janssens et al. (in prep.) and obtain probabilities for the simulated OB + BH, OB + stripped-star, and double main-sequence binaries.

The synthetic population is based on the stellar-evolution model grid presented in \citet{Jin_et_al_2024,Jin_et_al_2026}, performed with the stellar evolution code MESA \citep[Modules for Experiments in Stellar Astrophysics;][]{Paxton_2011,Paxton_2013,Paxton_2015,Paxton_2018,Paxton_2019}. The grid of modelled binaries spans initial masses between $5\,-\,100\,\Modot$ ($\log M_{1,i} [\Modot]\,=\,0.70\,-\,2.00$) with a logarithmic step size of $\Delta\log(M_{1,i}/\Modot) = 0.05$ for the primaries. Companion masses are then distributed according to initial mass ratios q$_{i}$ of 0.1\,-\,0.95 with a step size of $\Delta$\,q$_{i}$\,=\,0.05. The initial orbital periods $P_i$ range from 0.3\,-\,5011\,d ($\log P [\text{d}]\,=\,-0.5\,-\,3.7$) for $\log(M_{1,i}/\Modot) \leq 1.50$, ($M_{1,i}/\Modot \lesssim 31.6$) and 1.3\,-\,3162\,d ($\log P [\text{d}]\,=\,0.11\,-\,3.5$) otherwise with a step size of $\Delta\,\log(P_i/\text{d}) = 0.05$.

A synthetic population was created by drawing systems from this model grid. Each system in the grid was assigned a probability of occurring in nature by assuming a constant star-formation rate with an initial-mass distribution following \citet{Salpeter_1995} for the primaries and following the initial period and mass-ratio distributions presented in \citet{Sana_2012}
\begin{equation}
    \begin{split}
        \text{Prob}&(\log P_{\text{i}}) \propto (\log P_{\text{i}})^{-0.55},\\
        \text{Prob}&(q_{\text{i}}) \propto q_{\text{i}}^{-0.1}.
    \end{split}
\end{equation}
Systems with primaries satisfying $M_{\text{current}} \geq 8\Modot$ were selected as massive and intermediate-mass otherwise.

Using this synthetic population, we used the \texttt{gaiamock} tool\footnote{\url{https://github.com/kareemelbadry/gaiamock}} \citep{El-badry_et_al_2024} to simulate epoch astrometry for \Gaias DR4. We then fitted the simulated astrometric data and calculated $\mathcal{A}$ for each of those sources. From these, we calculated probabilities in the same way as previously explained.

Based on the receiver operator characteristic \citep[ROC;][]{Peterson_1954}, we can investigate the effect of using different probability cut-offs on the amount of false-positively (FP) classified stripped stars or double main-sequence systems\footnote{Note that we did not take into account triples for this calculation.}. Figure \ref{fig_ROC_probs} shows those RC curves for a varying probability cut-off and different fixed masses.  

The number of correctly classified BHs drops gradually compared to the number of FPs for both massive and intermediate systems (bottom panels of Fig. \ref{fig_ROC_probs}).  In consequence, the ratio of FPs over correctly classified BHs also drops steeply at higher values. Based on this, we select a threshold of $p>0.98$, corresponding to roughly the knee, to represent the main sample of candidates. This sample should contain the most amount of detectable BHs with the least amount of contaminants. However, using a 10$\Modot$ mass-estimate, this would still imply $\sim$25\% of FPs for the massive-star sample.

\subsection{High-probability Class III candidates}\label{subsec_candidate_results}
\begin{figure*}
    \centering
    \begin{subfigure}{0.49\linewidth}
    \includegraphics[trim= 0 5 0 5,clip,width = \textwidth]{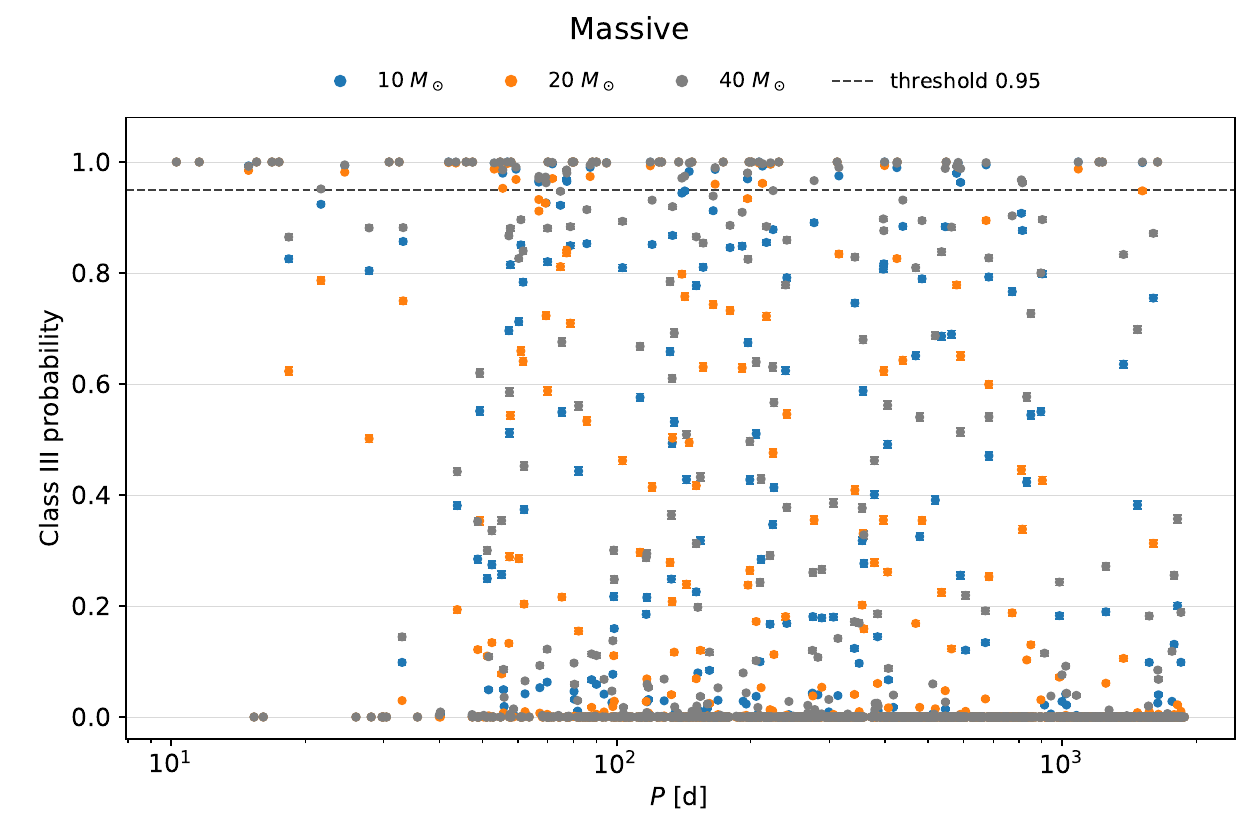}
    \end{subfigure}
    \begin{subfigure}{0.49\linewidth}
    \includegraphics[trim= 0 5 0 5,clip,width = \textwidth]{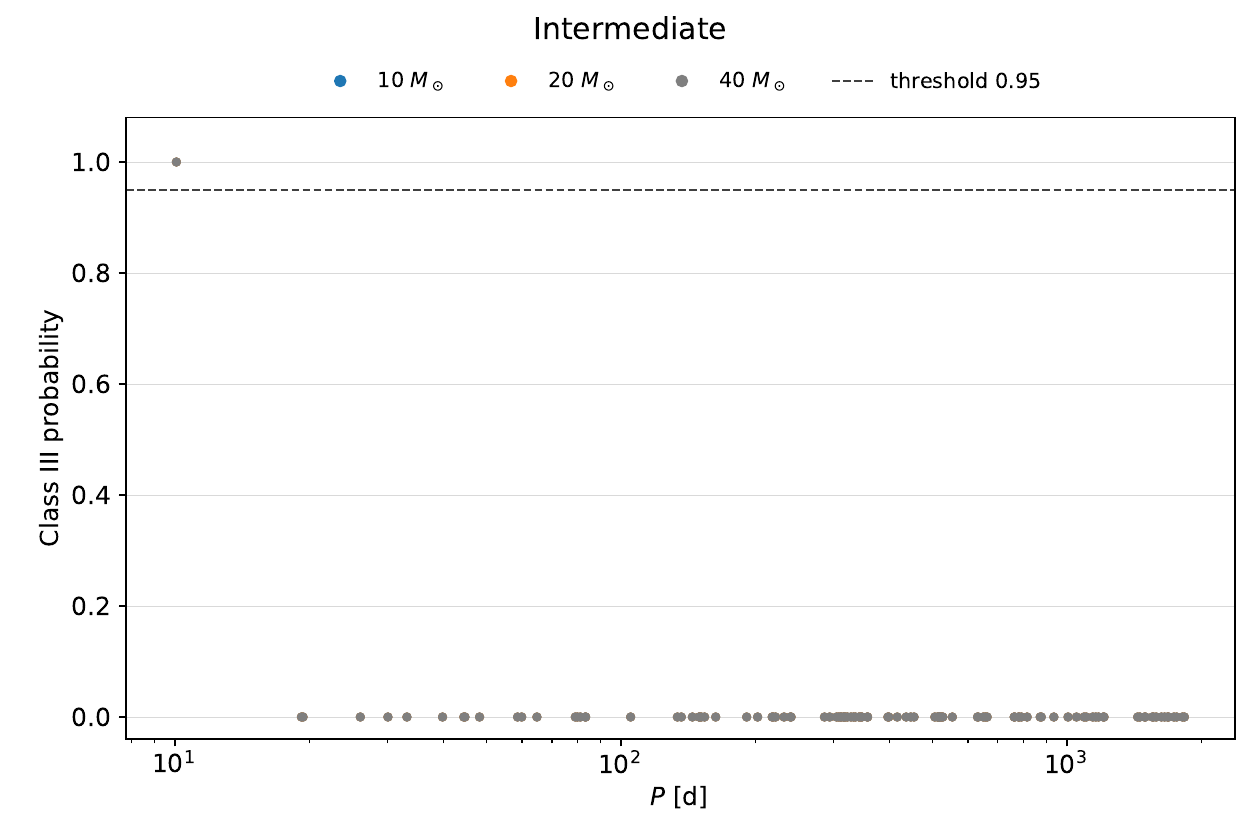}
    \end{subfigure}
    \caption{Class III probabilities for all targets with accepted astrometric orbital solutions for a primary mass of 10$\Modot$, 20$\Modot$, and 30$\Modot$ as a function of the orbital period. Each set of three-coloured dots corresponds to one target. The left and right panels are for massive and intermediate-mass stars, respectively. A probability of 0.95 is indicated by a dashed line.}
    \label{fig_probabilities}
\end{figure*}

The Class III probabilities for the ALS III targets with accepted orbital solutions passing our astrometric fitting cuts (Sect. \ref{s:astrometric_solutions}) are shown in Fig. \ref{fig_probabilities}. In general, when a source has a high probability of being a Class III source, this is the case for all three explored masses and is thus independent of the assumed primary mass, as shown in \citet{Janssens_et_al_2023} and Janssens et al. (in prep.). There seems to be a rather uniform distribution within which orbital periods are fitted and have high probabilities (see also Sect. \ref{subsec_candidate_BH_parameters}), so there seems to be no bias in the period space.

Tables \ref{tab_probs-m-reliable} and \ref{tab_probs-nm-reliable} list the high-probability candidates with their orbital solution and AMRF probabilities assuming a 10$\Modot$ main-sequence primary ($p_{\text{MS}}$). We also included the probability of being a Class III object if they were compared against AMRF curves for blue supergiants \citep[$p_{\text{BSG}}$,][]{Janssens_et_al_2023}. Even for some of these cases, the probabilities are still above our imposed thresholds. Therefore, we subdivide the main-candidates as Prime-Tier, having a probability above both sets of AMRF curves ($p_{\text{MS}}$,$p_{\text{BSG}}>0.98$), and the Second-Tier candidates, which satisfy only the cuts when using the standard main-sequence AMRF curves ($p_{\text{MS}}>0.98$ only).

Table \ref{tab_probs-m-reliable} also lists candidates which satisfy $p_{\text{MS}}>0.95$, where the contamination is only slightly higher ($\sim$30\%, Fig. \ref{fig_ROC_probs}). These are the Third-Tier candidates, which also includes one target with $p_{\text{MS}}~+~1\sigma_{p}~>~0.95$.

In total we have 21 Prime-, 33 Second-, and 11 Third-Tier candidates within the massive-star sample and one intermediate-mass target within the Prime-Tier. This includes 43 more sources than if we had only used the solutions in the NSS table (last column of Table \ref{tab_probs-m-reliable}).

\begin{figure}
  \centering
  \includegraphics[width=\columnwidth]{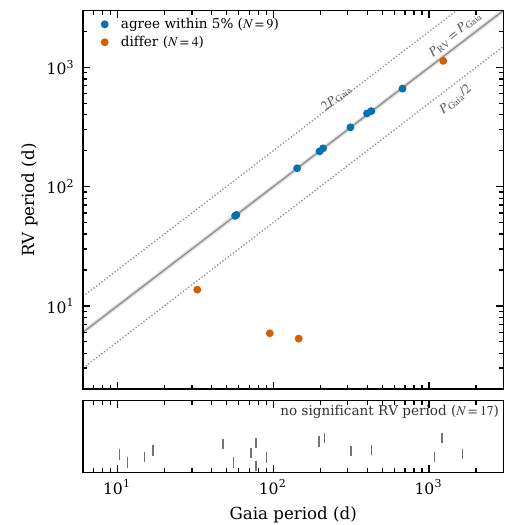}
  \caption{Period of the Gaia RVS radial-velocity curve compared with the
  astrometric period from Gaia. \emph{Top:} RVS-based periods against  Gaia astrometric periods, for the stars with at least eight
  usable epochs. Filled symbols are significant detections ( false-alarm
  probability $<10^{-3}$) and open symbols are tentative ones
  ($10^{-3}\le{\rm FAP}<10^{-2}$). Blue points have an RV period within 5\,\% of
  the Gaia period ($N=17$) and orange points do not ($N=5$). The solid line is
  $P_{\rm Spectro}=P_{\rm Gaia}$, the grey band is $\pm5\,\%$, and the dotted lines
  mark $2P_{\rm Gaia}$ and $P_{\rm Gaia}/2$. \emph{Bottom:} Gaia periods of the
  stars for which no significant RV period is found ($N=35$).}
  \label{fig:period_comparison}
\end{figure}

\begin{figure}
\centering
\includegraphics[width=.49\textwidth]{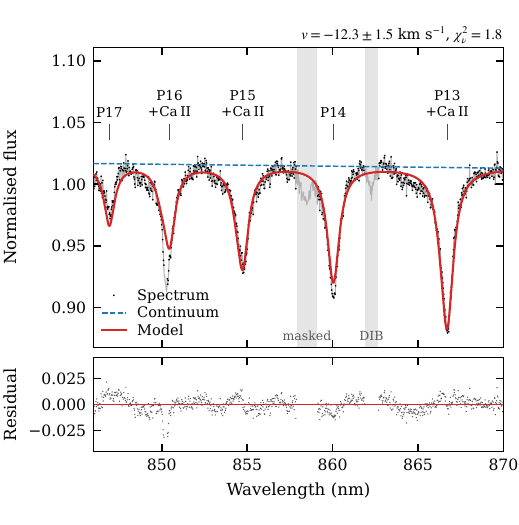}
\caption{Example fit of a Gaia DR4 RVS epoch spectrum of Gaia DR3 4093968702062993664.
\emph{Top panel:} spectrum (black dots: pixels used), continuum (blue dashed), and Voigt-profile model of the Paschen and Ca\,\textsc{ii} lines (red); the grey bands are masked.
\emph{Bottom panel:} residuals.
}
\label{fig:rvs_fit}
\end{figure}
\section{Complementary analysis}\label{sec_complementary_analysis}

\subsection{Obtaining radial velocities}
\subsubsection*{RVS spectra}
In total, 37 of the 65 targets in our initial candidate list have RVS spectra. 30 of these have at least 8 RVS epochs, while the median is at 27 epochs.
The epochs' RVS spectra (846–870~nm)  were fitted with Voigt profiles for the Paschen and Ca~II lines (Fig.~\ref{fig:rvs_fit}). 
The Paschen strengths and Lorentzian widths were varied smoothly with the upper level $n$ (strength $\propto n^{-k}$, width $\propto n^p$). 
The Gaussian and Lorentzian widths, and the two exponents, are common to all epochs of a given star (the median of its well-measured epochs), while the radial velocity (RVs), the two line strength variables for the Paschen and  Ca~{\sc ii} lines, and a first-order continuum are fitted per epoch. For Gaia~DR3~524183995230179968 (V$^*$ BM Cas; A5~Ia), the  Paschen lines are contaminated by emission and we used the N\,{\sc i} at 856.8 and 862.9~nm.

We first performed a $\pm400$~\kms\ grid search to obtain guess solutions, after which we performed a least-squares fit with a $5\sigma$ clipping of the individual pixels. The obtained least-squares errors are scaled by $\sqrt{\chi^2/dof}$. The interstellar band at 862~nm and an unidentified broad feature at 858.5~nm are masked. Epochs with a signal below $5\sigma$, a flat $\chi^2$ profile, an ambiguous or edge minimum, or RV errors above 50~\kms\ are not considered further.

For the 37 stars of the final sample with RVS spectra, 914 of the 1078 epochs (85\%) are usable. The median $\chi^2_\mathrm{red}$ is 0.8, the median error of the used epochs is $4.9$~\kms\ (16--84\,\%: $1.0$--$15$\,km\,s$^{-1}$), and depends strongly on the objects' magnitude.
At $G<8$ the median error is $1.5$\,km\,s$^{-1}$, at $8\leq G<10$ it is $5.8$\,km\,s$^{-1}$, at $10\leq G<12$ it is 9.4~\kms, and at $G\geq12$ it is $14$\,km\,s$^{-1}$.
Of the 34 stars with at least three used epochs, 32 (94\,\%) are variable at $p<0.01$.

\subsubsection*{Ground-based spectroscopy}
17 stars have ESO and eight have HERMES spectroscopy. Three have both. The ground-based velocities were measured using Gaussian profile fits to the He~{\sc i} and He~{\sc ii} lines (for XSHOOTER only the UVB-arm spectra with $R > 5000$, with errors floored at 12~\kms). We implemented two exceptions in the procedure. For HD~93146A (O7~V ((f))z) we also used the N\,{\sc iii}\,$\lambda$4634 sharp emission lines to obtain RVs. For V$^*$ BM Cas, we used the N~I lines as we did for the RVS spectra. Fig.~\ref{fig:ground_data} summarized the number of spectra and RV precisions obtained from the ground based data.

\subsection{Validation of the RVS radial velocities}

23 objects have ground-based RVs (ESO and HERMES line fits) and 37 have Gaia RVS epochs; 14 have both (Fig.~\ref{fig:ground_data}).
We investigated the robustness of the RVS radial velocities by comparing it to ground-based measurements. The absence of simultaneous observations make the comparison non-trivial. There are no simultaneous RVS and ground epochs for any star. There are only three measurements  pairs taken within 15~d, all three for 15 Sgr (RVS against UVES). Interestingly, they agree to within a few \kms.

We found that the strongest check is the periods: 13 objects show significant peaks in their RV-only  periodograms (false alarm probability $<0.001$); nine periods agree with the Gaia astrometric period within 5\%\ and the longest period system ($P\approx1200$~d) within 8\%\ (Fig.~\ref{fig:period_comparison}). Eight of the period stars also have ground-based data. The ground-based velocities agree with the RVS orbit to $6.3$~\kms\ root-mean-square (rms) over 107 epochs. The mean offset is $-$1.2~\kms; well within the uncertainty). The rms drops to 5.0~\kms\ after removing per-star offsets), with a per-star offset of $\pm8.7$~\kms, including epochs taken years from Gaia's (Figs.~\ref{fig:folded_ground} and \ref{fig:folded_ground_residuals}). This builds confidence that the RVS velocities are representative of the true motion of the studied objects,  with median uncertainties of $3.4$~\kms\ [16-84\%:1.4--12~\kms] and possible systematics zero-point difference of $\approx9$~\kms\ too.

\subsection{Photometry}\label{sec:photdata}
All stars have \Gaias photometric light curves. 
TESS products were recovered for 64 of the 67 stars (61 have more than two sectors). Of the remaining three, one star (Gaia DR4 4069469560083491712, $G = 5.7$) has full-frame-image coverage only, and two stars have no coordinates in the input list. We computed Lomb--Scargle periodograms \citep{Lomb1976,Scargle1982} up to half the baseline, a box-least-squares search \citep{Kovacs2002} for dips, and the excess scatter relative to the formal errors. Since the \textit{Gaia} scanning law imprints aliases at 63\,d, 1\,yr and 0.25\,d, we do not interpret peaks at these periods. To test for orbit-linked dimmings, we folded each light curve at the astrometric period $P_{\rm Gaia}$ and searched for the phase box (0.02--0.2 cycle) with the strongest dimming, requiring at least three points from two different cycles.  The variability criteria flag 47 of 67 stars in \Gaias and 44 of 64 in TESS; we did not attempt to classify this variability which could be physical (pulsations, rotation, ...) or result from underestimated error bars. Six stars are flagged as eclipsing binaries with periods from $\sim$1 to 200~d. They will be discussed in the next section. Beside these six objects, no  other systems show a significant recurring dimming at $P_{\rm Gaia}$  or at any period between 3.5 and 100\,d.

\section{Vetting of the high-probability targets}\label{sec_vetting_validation}

\subsection{Spectral type}\label{subsec_spectral_type_vet}
The AMRF value of a binary formed by two non-degenerate, luminous companions depends on the luminosity ratio between the two stars. In particular, it is sensitive to stellar structure through the mass-luminosity relation so that non-degenerate binaries with a supergiant component can reach higher AMRF values than those with main-sequence stars \citep{Janssens_et_al_2023}. The Class III region identifying unambiguous astrometric BH binaries should therefore be reduced accordingly for systems with known supergiants. We collected spectral types from the Galactic O-Star Spectroscopic Survey \citep[GOSSS,][]{Maiz-Apellaniz2016}, the ALS~III catalogue \citep{Pantaleoni_Gonz_lez_2025}, and SIMBAD \citep{simbad} and identified 18 supergiants (luminosity class I/Ia/Ib), 11 of which have their $p_{BSG}$, the probability that the systems are Class~III systems, falling below the 95\%-threshold adopted in Sect.~\ref{subsec_candidate_results}. These objects are vetted out as described in Table~\ref{tab:vetting}.

The mass-magnitude relation of bright giants (luminosity class II) is unknown. There are five sources which have a clean bright giant luminosity-class classification. Four of them would fail if using the blue-supergiant probabilities. We do not filter them out, but these sources should be treated with additional caution.

Furthermore, red supergiants and Wolf-Rayet (WR) stars do not follow either the main-sequence mass-magnitude relations or the blue supergiant ones. Red supergiants are already filtered out by their luminosity class; we further exclude WR stars from our candidate list.

\subsection{Contamination of nearby sources}\label{subsec_contamination_harmonic_amplitude}
We also check whether sources remain consistent point sources during the \Gaias observing period. This can be assessed by the parameter \texttt{ipd\_gof\_harmonic\_amplitude} (igha). The higher the value for igha, the more of the signal could be coming from potential neighboring sources. The published NSS solutions used a filter on igha, removing all solutions for sources with igha\,$>$\,0.5 for systems with $P<1$\,yr \citep{Arenou2026}. For these sources, orbital solutions tend to result in high inclinations and the short periods of aliases could drive up the mass functions.

In our high-probability Class III sample, six sources satisfy igha\,$>$\,0.5. They are listed in Table \ref{table_ipha}. Indeed, most of these sources have periods close to the harmonic periods (Eq. \ref{eq_harmonics}) and high inclinations. For the other sources, a fitting of the RVs could not confirm the astrometric orbital solution. With these high inclinations and relatively short orbital periods, we would expect detectable RV variations, suggesting a missmatch in the astrometric solution. Hence, we exclude these six systems from our list of OB+BH candidates.

\begin{table}
\centering
\caption{High-probability Class III sources with a DR4 \texttt{ipd\_gof\_harmonic\_amplitude} above 0.5.}
\label{table_ipha}
\begin{tabular}{lccc}
\hline
\hline
Gaia DR3 & ipha & $P_\mathrm{Gaia}$ [d] & $i$ [$\degree$] \\
\hline
6057356140408487808 & 1.758 & 11.6 & 106 \\
4152476297066998784 & 1.668 & 30.8 & 85 \\
%4093968702062993664 & 1.367 & 674 & 54 \\
4292005830153251456 & 0.767 & 45.9 & 92 \\
5336959523457775232 & 0.720 & 126 & 41 \\
278573060586130432 & 0.625 & 41.9 & 84 \\
5886534467681951232 & 0.717 & 10.1 & 95 \\
\hline
\end{tabular}
\end{table}

%Of those, only Gaia DR3 4093968702062993664 was already vetted out because it has a resolved companion with interferometry at a period in agreement with the astrometric orbital solution. Since for no other source the additional RVs could not confirm the orbital periods, we exclude the other six from our sample

\subsection{Confirmed luminous components}\label{subsec_confirmed_LCs}
We searched complementary spectroscopic, photometric and interferometric data and the literature for signs of a luminous companion.

\subsubsection*{Double lined-spectroscopic binaries}
As mentioned in Sect. \ref{sec_data}, we have ground-based spectroscopy for 23 of the targets in the selected Class III sources. For each of these sources, we searched for obvious double-lined spectroscopic binaries (SB2s) by comparing a single- and two-component Voigt profile fitting to the He~I lines of ground-based spectra, and a two-template fit to the RVS data. We also performed a visual inspection of the line profiles. We note that the RVS SB2 detection is limited to large separation-only ($\gtrsim 80$~\kms) and to stars with absorption lines. We could not identify any object with a clear SB2 profile.%This flags $\ups$~Sgr, HD~93146A and HD~10756 as SB2 and 

A literature search  revealed $\upsilon$~Sgr  \citep{KHY2006} and HD 93146A \citep{MHC2017} as SB2 following a spectral disentangling analysis in both cases. The reported period of 137.9~d and 1131~d, respectively, are in agreement with the Gaia astrometric periods that we measured.  15~Sgr and HD~164402 have both been flagged by \citet{CHN2012} as SB2. A visual inspection of the ESO archival data failed to reveal the SB2 signature 15~Sgr and a tentative detection at best in the He~I 4388 line of HD~164402. Based on this, we reject $\upsilon$~Sgr and HD~93146A and make notes about a potential SB2 nature of HD~164402 and 15~Sgr. 

\subsubsection*{Eclipsing binaries}
Following our analysis of the Gaia and TESS light curves, six stars are flagged as EBs. Gaia DR3 5542548715887064192 (CD-35~4659; A2~I) is  detected both by Gaia and TESS. It shows eclipse-like, flat-bottomed dimmings of about 0.33\,mag, and lasting 6--7\,d, in TESS sectors 35, 61, 62 and 89, with partial events in sectors 8, 34 and 88. They recur with $P_\mathrm{phot}=32.507\pm0.012$\,d, consistent with the astrometric period of $32.485\pm0.024$\,d.  The depth and duration imply a companion of roughly half the stellar radius, so the companion cannot be a compact object.

Gaia DR3 524183995230179968 (V$^*$ BM Cas; A5~Ia) is flagged by Gaia but cannot be confirmed by TESS owing to the long period of the system. Three dips are visible in the Gaia epoch photometry and the periodogram suggests a Gaia photometric period of $P_\mathrm{phot}=98.78$. The latter is about half the astrometric period of $198.11 \pm 0.49$~d, and probably results in a $P_\mathrm{Gaia}/2$ detection due to the spare Gaia sampling.

Both these systems were known EBs: CD-35 4659 is listed in VSX with $P = 32.510$~d, and BM Cas is an EB + SB1 with $P = 197.28$~d; we therefore reject both. 

The four additional EB candidates (SS~223, CPD$-$58~2721, CD$-$31~5070 and TYC~8958-3381-1; periods 1.228, 1.188, 1.098 and 0.915\,d) are only detected in the TESS light curves. None of these periods is related to the astrometric periods of 90--230\,d. Folding the data shows that all four signals are present in every sector, but only SS~223 is eclipse-like. CPD$-$58~2721 and CD$-$31~5070 show smooth double-wave variations of about 3\,mmag with a periodogram peak at half the BLS period, as expected for ellipsoidal variability, but it could also be due to  rotation or pulsation, and we cannot discriminate between these. TYC~8958-3381-1 shows a sinusoid of 0.183\,d, and its BLS period is exactly five times this value, so the BLS detection is an artefact of a pulsation-like signal. The eclipses of SS~223 do not originate from the astrometric companion, since the orbital period is 173\,d. If they come from a close inner pair, the system is a hierarchical triple and its astrometric orbit cannot be attributed to a dark companion without further analysis, as for the other eclipsing binaries of the sample and we do not reject any of these four stars.

Three additional EB are listed in the literature: [W76b] BBII 31 (13~d; unconfirmed by our analysis where a period of 2.33~d was detected), HD 190467 (an uncertain Be star; 15.54~d in the SB9 catalogue but no eclipses detected in phase-folded \Gaia or TESS light curves phase-folded with such a period) and $\upsilon$~Sgr (confirmed by us, but was already rejected as SB2). Overall the EB search results in only two  rejections.

%For the 20 candidates whose orbital solutions suggest the highest probability of showing eclipses, 
%In addition, for the 20 candidates whose orbital solutions suggest the highest probability of showing eclipses, inspected the TESS \citep[][Transiting Exoplanet Survey Satellite]{Ricker_et_al_2015_TESS} photometric light curves using the TESS-SPOC \citep{Caldwell_et_al_2020_TESS-SPOC} and QLP \citep{Huang_et_al_2020_a_TESS-QLP-I, Huang_et_al_2020_b_TESS-QLP-II, Kunimoto_et_al_2021_TESS-QLP-III, Kunimoto_et_al_2022_TESS-QLP-IV} pipelines. 

%The only star for which the photometric period match the Gaia period is DR4 5542548715887064192. This system shows deep, long-duration primary eclipses. We note that we see no clear signals of secondary eclipses; the orbital solution suggests that this is because the objects pass in front of each other only once per period due to orbital eccentricity.

\subsubsection*{Interferometric binaries}
Three of our 67 candidates have interferometric data. $\upsilon$~Sgr data shows a strongly resolved halo, making detection of faint companions difficult. We did not push the analysis further as the star is a confirmed EB+SB system. HD 190 467 ( $P_{Gaia} = 56.8$ d; confirmed by the spectroscopic orbit) has single 2022 CHARA epoch which we used to detect a 3.1 mas companion \citep{Rivinius2025}. Such companion is wider than the \Gaias pair (whose orbit is about 0.7 mas, below the CHARA resolution). 15~Sgr (O9.7~Iab) is a known interferometric system \citep{2014Sana}.  A preliminary interferometric orbit gives $P = 673\pm10$~d, with matching eccentricity and inclination, though the \Gaias orientation is rotated by about 20$\degree$ (the half period of 338 d is not formally excluded by the interferometry alone). Interestingly, 15~Sgr also has \texttt{ipd\_gof\_harmonic\_amplitude}\,=\,1.367. This high value is most likely related to the interferometric companion.

$\upsilon$~Sgr and 15~Sgr were already rejected; we do not reject HD~190467 as the interferometric companion seem to indicate a hierarchical triple rather than the \Gaias unseen companion.

\subsection{Short period systemss}\label{subsec_vetting_shortP}
In our high-probability Class III sample, 22 binaries have \Gaias astrometric solutions with $P_\mathrm{Gaia}<60$ days. We pay special attention to these given the large number of aliases of the \Gaias scanning law in this short-period region. 

The first test is performed by comparing orbital periods (in any period range) from \Gaias astrometry with those from spectroscopy for the 15 systems for which we have both (Fig.~\ref{fig:period_comparison}). Of these 15, the astrometric and pectrosopcic periods  agree within 1\%\ in 11 cases (BM Cas, CD-31 5365, HD 113606, HD 113422, HD 110639, HD 90615, 15 Sgr, HD 164402, $\upsilon$ Sgr, HD 190467), while BD-13 1825 agrees within 10\%\ (1102 d~against 1232~d). The shortest period where the RV period and the \Gaias period agree is about 57 d (HD 190467,
CD-31 5365). 19 systems have astrometric periods below that limit, 7 of which have more than 10 RVS and/or ground-based velocities. BD+30 1048 has a maximum peak in its RVS periodogram at 53.5~d, close to the astrometric period of 55.5~d and it is possible to obtain a joint orbital fit.  Westerlund 1 W 23a ($P_\mathrm{Gaia}=54.7$~d) has 12 GIRAFFE spectra with a weak peak-to-peak amplitude of 20~\kms, i.e. just slightly larger than expected from the GIRAFFE RV precision. 

HD 141926 only has 2 RV points, revealing strong RV variability, compatible with the astrometric \Gaias period of 54.6~d. Four additional systems between 40 and 55~d have insufficient RV data to test the \Gaias period. CD-35 4659 has a reported 32.51~d EB period, matching the astrometric period. The spectroscopic period that we computed is, however, of 13.7 days, but a joint solution with a period forced close to 35~d show a reasonable RV curve.

We also estimated the expected amplitude of the RV variations given the \Gaias period and inclination, and assuming a 10$\Modot$\ luminous star and +  5$\Modot$ dark companion. No system with $P_\mathrm{Gaia}<30$~d survive this test, while most system with $30~<~P_\mathrm{Gaia}/\text{d}~<~55$ are compatible (though we note the poor quality of the RV sampling). The exception in this latter range is Westerlund 1 W 23a discussed above and already rejected due to its supergiant nature. In short, this section shows that we cannot confirm \Gaias orbital solution for systems with periods $P_\mathrm{Gaia}\lesssim55$~d, and many of these systems have likely uncertain binary solution, either biased by aliasing or spurious detections.  More data is needed to confirm whether these astrometric orbital solutions are correct. Given their AMRF values relies on the astrometric solution, wthese are unreliable and we vetted them out.
As all 18 systems with $P_{\mathrm{\Gaia}}$ below 55 d are thus rejected. Ten are rejected only by the period cut. The other eight were already rejected by another criterion.

\subsection{RV vs astrometric orbit}\label{subsec_RV_compare_astro}
If the companion is dark, the astrometric orbit alone fixes the RV semi-amplitude of the primary, $K_1=2\pi a_0\sin i/[\varpi P\sqrt{1-e^2}]$ ($a_0$ in au), independently of any assumed mass. A luminous companion would make $a_0$ smaller and $K_1$ underestimated, so an observed scatter far below the prediction argues against the orbit. For the 19 surviving stars with at least five RV epochs, we use Monte-Carlo samplings to compare the observed rms with that expected for an orbit of this $K_1$, $e$ and $\omega$, observed at random orbital phases with the measured errors. We  record the probability $p$ that such an orbit gives a RV scatter as small as observed. 

Nine stars have $p<0.01$ (HD~10756, BD$+$30~1048, BD$+$58~447, [NH52]~73, TYC~8958-3381-1, CD$-$31~5070, HD~322956, CD$-$31~5365, BD$-$13~1825). In seven of them (all but CD$-$31~5365, where the observed rms is 76\% of the prediction, and BD$-$13~1825, whose 1231~d period exceeds the RV baseline so that random phases are not valid) the observed rms is 4--60\% of the prediction, so they are inconsistent with a dark companion on the Gaia orbit; HD~10756 is the clearest case (3~km\,s$^{-1}$ observed against 75~km\,s$^{-1}$ predicted, 105 epochs). Five stars (HD~190467, HD~113606, HD~110639, HD~90615 and HD~300491) are consistent, and five (CD$-$61~4751, LS~II$+$30~9, CD$-$38~4168, TYC~7380-1046-1) vary more than predicted, which indicates additional variability or a different orbit rather than a rejection. Fifteen stars have too few epochs to be tested.
In total, another seven objects are thus rejected by this criterion.

\subsection{Implied companion mass}\label{subsec_implied_mass}
From the astrometric mass function $f_{M,a}=(a_0/\varpi)^3 P^{-2}=M_2^3/(M_1+M_2)^2$ (dark companion), we solved for $M_2$ for primary masses of 10 and 5~$M_\odot$, using the $1\sigma$ lower bound on $f_{\rm astro}$ to be conservative. A companion above about 30--50~$M_\odot$ is implausible even for a black hole, and a more massive luminous companion  would be seen as an SB2 or dominate the system flux si much that it would have an earlier spectral type . TYC~8958-3381-1 ($f_{\rm astro}=277\pm96~M_\odot$) requires $M_2>200~M_\odot$ even at $1\sigma$ and is rejected as unphysical; the system was already rejected based on the previous criterion. CD$-$31~5070, BD$-$13~1825, and SS~223 have lower bounds of 32, 23 and 24~$M_\odot$ for $M_1=10~M_\odot$ (26, 18 and 19 for $5~M_\odot$) and are flagged as extreme: they require either a very massive primary, a hierarchical system, or a spurious orbit. No star has a lower bound compatible with a neutron star ($M_2>4~M_\odot$ for all, even for $M_1=5~M_\odot$), so the test removes none on the low-mass side.

\section{Discussion \& Conclusion}\label{sec_discussion}

The number of high-probability Class III candidates has now been reduced into a list of 23 candidate OB+BH binaries, checked against spectral types (Sect.~\ref{subsec_spectral_type_vet}), close neighbours (Sect.~\ref{subsec_contamination_harmonic_amplitude}), obvious luminous companions (Sect. \ref{subsec_confirmed_LCs}) and , reliable (Sects.\ref{subsec_vetting_shortP}) and physical orbital solutions (Sects.~\ref{subsec_RV_compare_astro}, \ref{subsec_implied_mass}). Table \ref{tab:vetting_ok} lists the properties of these 23 OB+BH candidates. 

Focusing on the 30 non-supergiant binaries with $P_\mathrm{Gaia}>55$~d in our initial list of 67 candidates, 21 of them (70\%) survived. The  vetting cause is the discrepancy between the RV scatter and the astrometric orbit (5 objects), and the presence of an SB2 or EB signature (3 objects). Simulations show that the AMRF criteria that we used is  expected to produce about  20-30\%\ false positive, resulting  from double main-sequence and stripped-star binaries (Sect.~\ref{subsec_classIII_criterion}, see also Janssens et al.~in prep.). This is remarkably close to our down-selection function.

The Janssens et al.\ estimates do not include any contamination from hierarchical triples, which may contribute a few more false-positives. However, the inner binary in these hierarchical might be expected to reveal themselves as short-period SBs. Currently, we only have one such system in our sample, for which the outer companion can either be another luminous star or a dark companion. %Furthermore, several systems have no reported luminosity class or uncertain spectral types. Additional data is needed to validate or reject these sources.

\subsection{Comparison with the BH candidates in \citet{GaiaCollaboration2026bh}}
With \Gaias DR4, 23 new BHs and $\mathcal{O}(100)$ candidates\footnote{available in the \texttt{gaiadr4.bh\_two\_body\_orbit} table} have been discovered \citep{GaiaCollaboration2026bh}. These candidates are based on the NSS solutions and no refitting has been performed. None of our candidates are among the 23 confirmed BHs. Two Prime-Tier candidates did make it into the candidate list (Gaia DR3 5336782399021286784 and Gaia DR3 5350445548988371456). None are among the refuted or unreliable candidates.

The quantity used for the published BH binaries in \citet{GaiaCollaboration2026bh} is the astrometric mass function, $f_{M,a}=(\alpha_0/\varpi_{\rm corr})^3P^{-2}$, with the period in years and the parallax corrected for the DR4 bias, as well as a hard cut of 2 $\Modot$ for the mass function \citep[Sect. 2.1 in][]{GaiaCollaboration2026bh}. For a dark companion this is the same information as the AMRF at a fixed primary mass, through $f_{M,a}=\mathcal{A}_{10}^3\times 10\,\Modot$. An AMRF of 0.6 is therefore the point at which a $>$10 $\Modot$ primary corresponds to $f_{M,a}<2$~$\Modot$. The median $\mathcal{A}_{10}$ in the Second-Tier is 0.48, and in the Third-Tier 0.42, corresponding to mass functions of $\sim$1.1 and $\sim$0.8 $\Modot$, respectively. Both tiers sit below the published threshold on our own orbits. The Prime-Tier is higher, with a median $\mathcal{A}_{10}$ of 0.78 and a mass function near 4.7 $\Modot$, but that value is measured on our solutions. It is not the mass function stored for the same stars in the NSS tables.

Where an \texttt{Orbital} or \texttt{AstroSpectroSB1} solution is published, the parallax bias has to be taken out before the comparison. For these stars the bias is about $-0.06$ mas, which is a large correction on parallaxes of a few tenths of a mas, and it lowers $f_{M,a}$. Four published orbits are above 2 $\Modot$ on the raw parallax. After the correction only two remain there: Gaia DR4 5336782399021286784, with a corrected mass function of 2.2 $\Modot$, and Gaia DR4 5350445548988371456, with 2.9 $\Modot$. The other two systems fall below the cut, from $f_{M,a}=2.8$ to 1.8 $\Modot$ for Gaia DR4 5328331174685168384 and from $f_{M,a}=3.5$ to 1.3 $\Modot$ for Gaia DR4 5522102060223526528. Passing $f_{M,a}>2$ $\Modot$ is also not enough for a secure candidate. The unseen star must still be at least twice as massive as the luminous star. For a 10 $\Modot$ primary, this needs a companion above $\approx20$~\MSun, or $f_{M,a}\gtrsim 9$. A dark 10 $\Modot$ companion on a 10 $\Modot$ star gives $f_{M,a}\approx 2.5\,\Modot$. Gaia DR4 5336782399021286784 has published masses of 4.1 and 6.1 $M_\odot$, and Gaia DR4 5350445548988371456 has no luminous mass in the NSS mass table. Both therefore stay in the uncertain category.

The remaining difference is that a high AMRF on our orbit often has no published orbital solution to compare with. Twenty-seven sources have $f_{M,a}>2$ on our solution and no Orbital or AstroSpectroSB1 entry, 19 of them in the prime tier. The black-hole search did not repeat the orbital fit on the epoch astrometry. It did inspect the OrbitalPoorlyConstrained solutions, of which 25 in the whole release have a mass function above 2 $M_\odot$, and left them out because the uncertainties were too large to be useful. Those solutions are not in the candidate table at any confidence level. None of our Class III sources carries an OrbitalPoorlyConstrained solution. Where our AMRF and the published list disagree, the source is absent from the NSS orbital tables, rather than present there with a poorly constrained orbit.

\subsection{Additional BH candidates}\label{subsec_additional_BHs}
Here, the prime focus was on identifying astrometric BH candidates among a population of massive stars in the ALS III. Several more BHs and BH candidates could be lurking in the vast amount of \Gaias DR4 data. For example, as published by \citet{GaiaCollaboration2026bh}, 23 BHs are found orbiting around lower-mass stars and many more BH candidates are presented. There could also be more massive stars not in the ALS III (see e.g. Mahy et al. in prep.).

Interestingly, we have no accepted candidates in the intermediate-mass sample, as the only candidate was filtered out during the validation process (Sect. \ref{subsec_contamination_harmonic_amplitude}). The ALS\,III is primarily a massive-star catalogue, resulting in a very small ($\sim1600$, Table \ref{tab_nss-crossmatch}) sample of intermediate-mass stars. Hence, a search on a larger catalogue of intermediate-mass stars could reveal several more BH candidates.

Furthermore, there could be several binaries which do host a BH but have observational AMRF values below the maximum of the triple curves, for example, due to a low mass ratio. These would also not be classified as BH candidates in this work. A cut-off for a 10\,$\Modot$ star would be at a mass-ratio $q\sim0.7$. Hence, any unseen companion below $7\Modot$ would not be detectable with our method. This minimum mass increase with increasing primary mass, and increases with increasing luminosity class of the primary.
\begin{figure*}
\centering
\includegraphics[width=\textwidth]{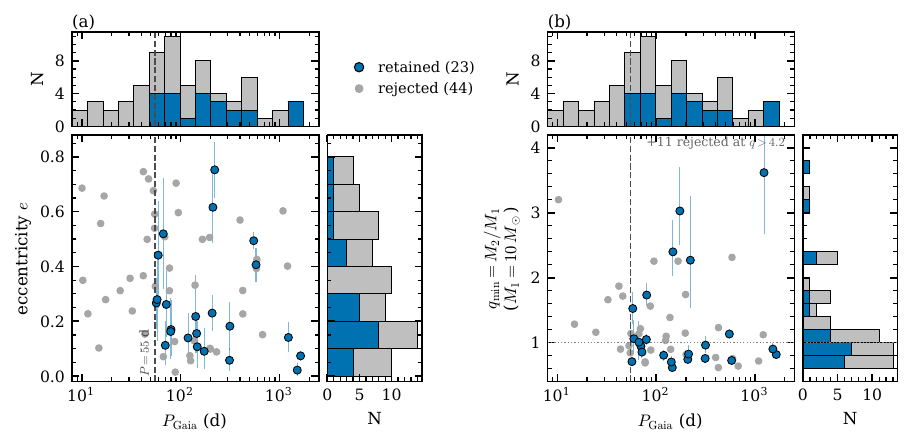}
\caption{Period--eccentricity (left) and Period--mass-ratio diagrams, and their marginal distributions, of the 67 BH+OB candidates, from the \emph{Gaia} DR4 astrometric orbits. Blue symbols show the 23 candidates retained by the vetting, with $1\sigma$  uncertainties; grey symbols show the 44 rejected candidates. The dashed line marks the 55~d period cut. A primary mass of $M_1=10$~\MSun\ has been assumed to estimate the mass-ratio.}
\label{fig:pe}
\end{figure*}

\subsection{Impact of removing period aliases within 1\%: AS 386}\label{subsec_impact_vetting}
Due to harmonics in the derived astrometric periods, we have cut out orbital solutions with periods within 1\% of these harmonics (Sect. \ref{subsec_astrometric_cuts}). However, this does not inherently imply that some of the orbital periods within these ranges could not be the true orbital period of the system.

A good example of this is AS 386 (Gaia DR3 2061686870220386816). It was first reported as a BH candidate by \cite{Khokhlov_et_al_2018_AS386}, with a reported orbital period of $P = 131.27 \pm 0.09$\,d from spectroscopic measurements of radial velocities. The astrometric orbital period fitted in this work was $P=130.89\pm0.23$\,d, in agreement with the spectroscopic orbit. This orbit has also been confirmed by \citet{Shangyu_Shilong_2026_AS368}, who fitted the astrometry and spectroscopy simultaneously. Interestingly, AS 386 also does not have a published NSS solution. However, since this orbital period is confirmed with spectroscopy, we can estimate the mass of the companion.

Assuming a mass of 10(20)\,$\Modot$ for the primary, we find $\mathcal{A} = 0.94\pm0.07$ ($0.75\pm0.06$), resulting in a 100\% probability when using both the main-sequence and blue-supergiant curves. The mass function of AS 386 then becomes $f = \mathcal{A}^3M_1 = 8.3^{+2.0}_{-1.7}\,\Modot$. Assuming a 10 (20) $\Modot$ primary, the minimum mass of the unseen companion $M_{\text{2,min}}$ is $19.2^{+2.7}_{-2.4}$ ($26.2^{+3.5}_{-3.2}$)\,$\Modot$. This confirms that, indeed, AS 368 hosts a massive BH with $M_{\text{BH}}>20\,\Modot$, depending on the mass of the luminous star. Within 2$\sigma$, $M_{\text{2,min}} < 5\,\Modot$ can never be satisfied (i.e. $M_{\text{2,min}}$ cannot be less than the typical assumed minimum mass of a BH).

\subsection{Candidate BH+OB parameter distributions}\label{subsec_candidate_BH_parameters}
Figure \ref{fig:pe} shows the periods and eccentricity distributions of the surviving 23 OB+BH candidates. Interestingly, the eccentricities are skewed toward lower values, in favour of small kicks and direct collapse scenarios\citep{Janssens_et_al_2022,2025Willcox}. The periods are rather flat but is cannot explore the short-period contribution that is expected from stable Case A interaction \citep{Langer2020}. Further characterisation of short-period systems is needed to explore this crucial separation range.

\citet{Janssens_et_al_2022} used \citet{Langer2020} binary population synthesis to investigate the detected number of \Gaia OB+BH binaries and their orbital properties for a number of core-collapse and kick scenarios. They specifically implement a Full Collapse, Rapid Collapse and Delayed collapse physics \citep{Fryer_2012}, as well as three different kick scenarios: NoKick, Fallback Kicks following the prescription of \citet{Fryer_2012}, and NS kicks from \citet{Hobbs_2005} ($\sigma_\text{kick}=265$~\kms).

If the candidates in our sample turn out to indeed host BHs, the absence of a large number of high-eccentricity systems in our sample of candidates clearly disfavours a NS kick. In contrast, the fallback kick scenarios are expected to produce a broad range of eccentricities with a peak around $e\approx 0.3$ \citep[see fig.~9 in ][]{Janssens_et_al_2022}. Should the eccentricity distribution of Fig.~\ref{fig:pe} be confirmed, Fallback-Kicks could explain about half our population. The overabundance of low-eccentricity systems would lend clear support to a significant population of BHs produced without significant kicks, e.g.\ through direct collapse \citep[see ][ for a discussion of the kicks on the eccentricity of newly born OB+BH systems]{2025Willcox}. Alternatively, if all of our candidates would be disproved as containing a BH, the complete absence of OB+BH binaries in the ALS III would support a scenario in which BHs form with strong kicks. This highlights the importance of pursuing the validation of these candidates.

\citet{Janssens_et_al_2022} also showed that based on the observed systems in \Gaia, information on the collapse scenario could be retrieved. However, collapse physics leave little to no imprints in the period or eccentricity distributions \citep[figs.~9 and 10 in ][]{Janssens_et_al_2022}. Information, however, is imprinted in the mass-ratio distributions (see their fig.~F1). To estimate the mass-ratio of our systems, we assumed a primary mass of 10~\msun\ and estimated $q_\mathrm{min}$ from the astrometric mass function (Fig.~\ref{fig:pe}, right panel). The lack of low-mass ratios  in our sample ($q_\mathrm{min}<0.5$) disfavours the Delayed-Collapse scenarios while an abundance of systems in the range ($0.5<q_\mathrm{min}<1.0$) is compatible with the Full-Collapse and Rapid-Collapse scenarios. 

While these comparison are qualitative at best, and lack detailed impact of the binary interaction physics on the black hole properties \citep[e.g.][]{Schneider2023}, this illustrates the importance of increasing the number of OB+BH systems robustly identified and characterised, and the necessity to pursue the vetting of the candidates that we present in this work.

%of the systems need to be known \citep[see e.g. fig. 10 or F1 in][]{Janssens_et_al_2022}. This is currently not the case. Therefore, in order to know whether BHs form with a significant amount of mass loss, the masses of these BHs need to be derived first.

\begin{acknowledgements}
The authors are grateful to Pablo Huijse and Maarten Dirickx for the downloading and organising of the data on the servers. 
This work has made use of data from the European Space Agency (ESA) mission {\it Gaia} (\url{https://www.cosmos.esa.int/gaia}), processed by the {\it Gaia} Data Processing and Analysis Consortium (DPAC, \url{https://www.cosmos.esa.int/web/gaia/dpac/consortium}). Funding for the DPAC has been provided by national institutions, in particular the institutions participating in the {\it Gaia} Multilateral Agreement. This research has used data obtained from the ESO Science Archive Facility. This work has used archival data from the Mercator Telescope, which is operated on the island of La Palma by the Flemmish Community thanks to the IRI-FWO projects with code I000521N and I000325N. 
This research is supported by the Flemish Government under the long-term structural Methusalem funding program, project SOUL: Stellar evolution in full glory, grant METH/24/012 at KU Leuven. It is also supported by the Research Foundation – Flanders (FWO) (grant agreement G0ABL24N).  DP acknowledges financial support from the FWO in the form of a junior postdoctoral fellowship No. 1256225N. 
This research has made use of the SIMBAD database, operated at CDS, Strasbourg, France. 
This paper includes data collected with the TESS mission, obtained from the MAST data archive at the Space Telescope Science Institute (STScI). Funding for the TESS mission is provided by the NASA's Science Mission Directorate.

\end{acknowledgements}

\bibliography{References}

\newpage%~\newpage
\onecolumn
\begin{appendix}

\renewcommand{\thefigure}{A\arabic{figure}}
\setcounter{figure}{0}
\renewcommand{\thetable}{A\arabic{table}}
\setcounter{table}{0}
\section{Figures for the validation of RVS spectral RVs}

\begin{figure*}[b!]
  \centering
  \includegraphics[width=\textwidth]{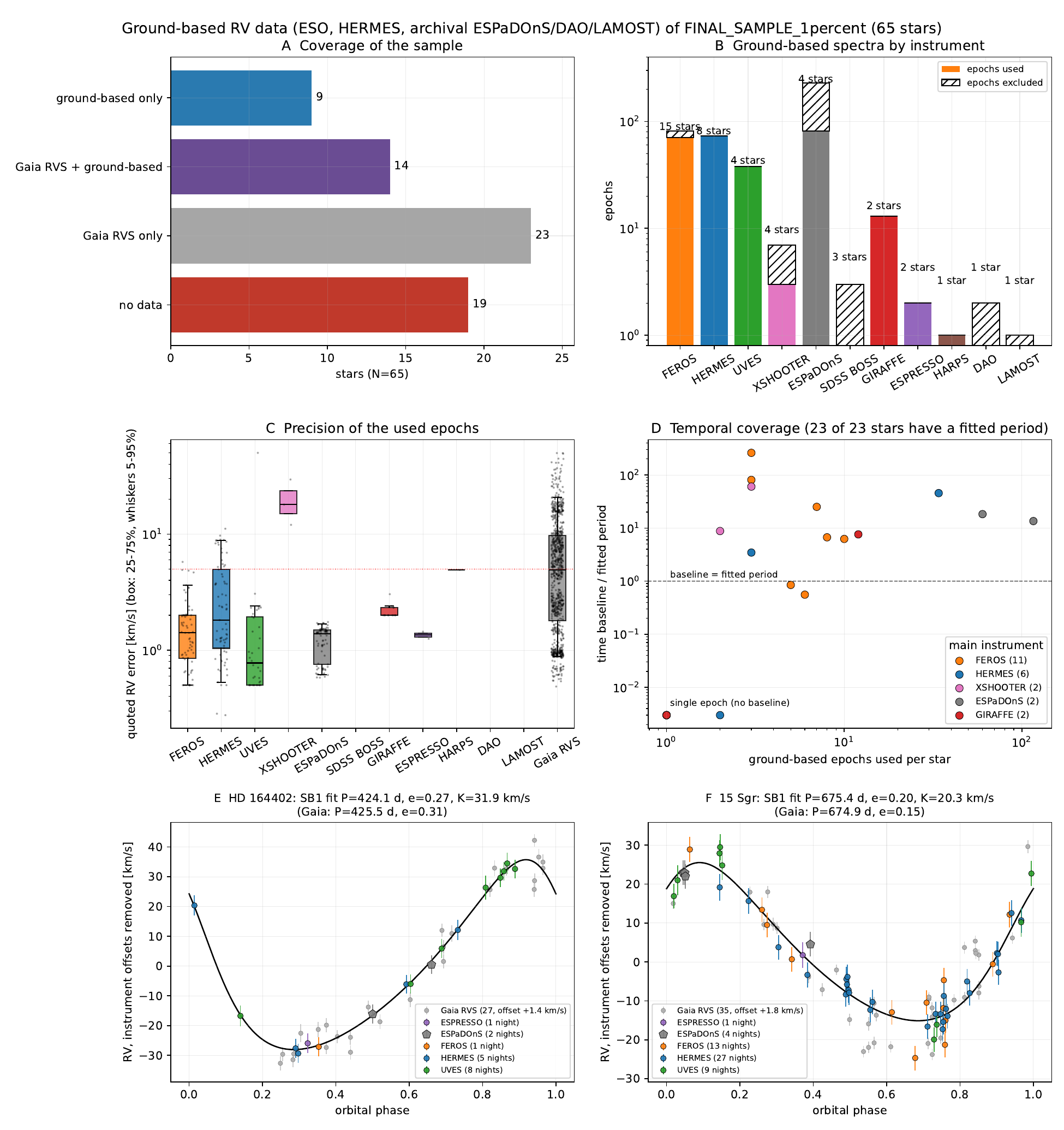}
  \caption{Ground-based radial velocities of the 111 stars of the final sample,
  from the consolidated RV database (line fits of ESO and HERMES archival spectra).
  \textbf{(A)}~Coverage of the sample.
  \textbf{(B)}~Epochs per instrument, with the number of stars
  above each bar. Hatched: rejected epochs.
  \textbf{(C)}~ RV errors of the epochs used, per instrument. Boxes span the 25--75\,\% range and whiskers the 5--95\,\% range;
  the dotted line marks 5\,\kms.
  \textbf{(D)}~Time baseline of the ground-based data relative to the Gaia orbital
  period, against the number of epochs per star, for the 23 stars with a Gaia period.
  Points at the bottom have a single epoch. Colours give the instrument with the most
  epochs.}
  \label{fig:ground_data}
\end{figure*}

\begin{figure*}
  \centering
  \includegraphics[width=\textwidth]{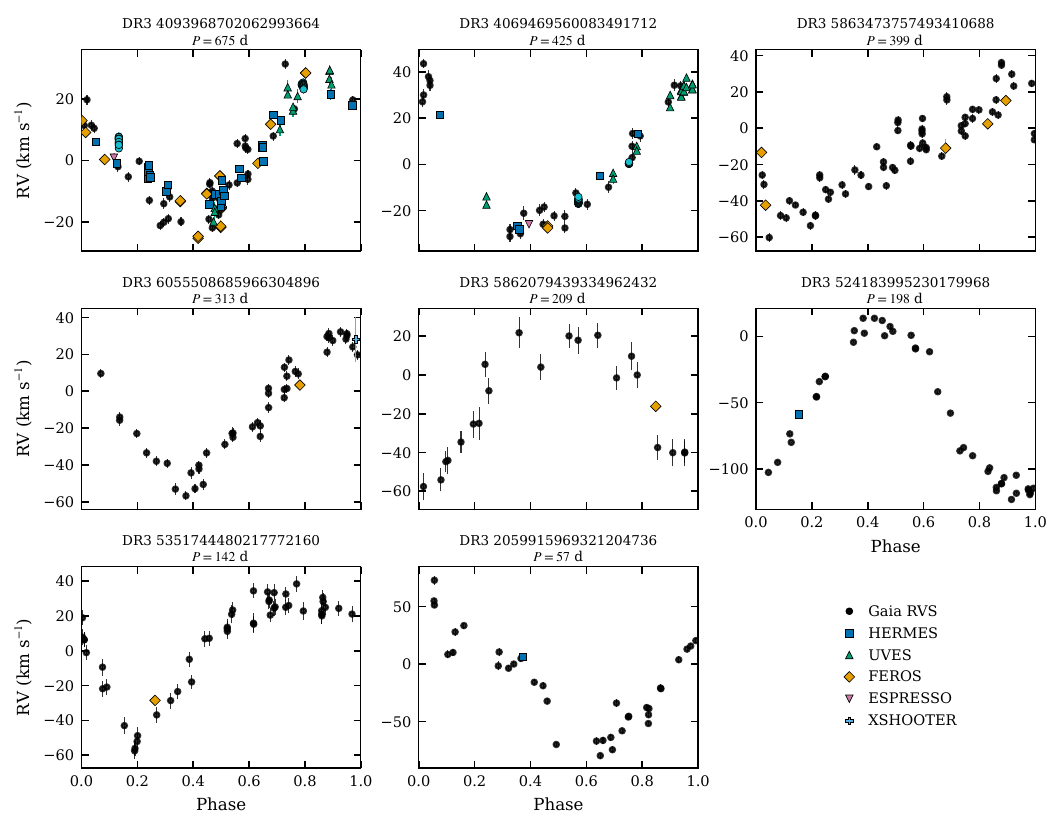}
  \caption{Gaia RVS radial velocities (black circles) phase-folded on the Gaia
  DR3 orbital period, compared with ground-based velocities for the seven stars
  whose RV period agrees with the Gaia period to within 5\,\% and that have at
  least one ground-based spectrum (see legend). Phase 0 is the time of periastron passage of the Gaia astrometric orbit; the
period is the astrometric period. For Gaia DR3 3044544918478333824 the RV period (1134\,d)
  differs from the astrometric period of 1232\,d, and the RVS velocities do not
  fold into a clean curve. For Gaia DR3 524183995230179968 the velocities are
  measured from the narrow N\,\textsc{i} lines. }
  \label{fig:folded_ground}
\end{figure*}
\newpage
\begin{figure*}
  \centering
  \includegraphics[width=\textwidth]{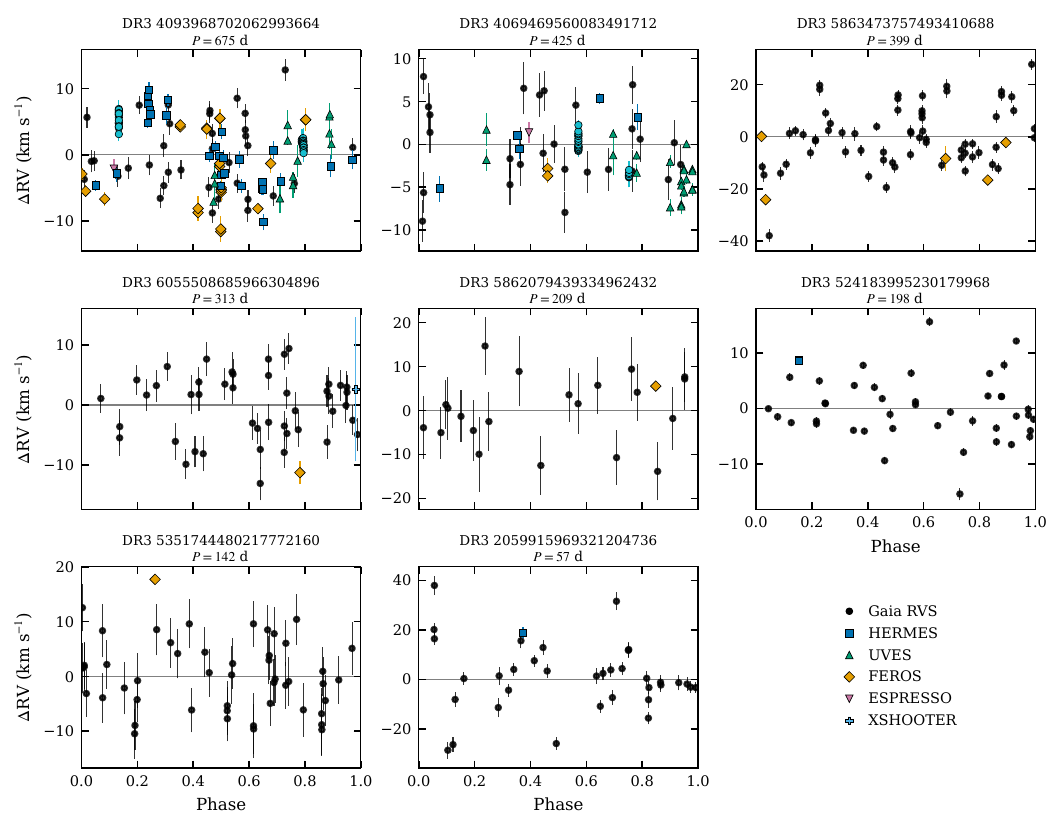}
  \caption{Same as Fig.~\ref{fig:folded_ground}, but for the residuals of the radial velocities with respect to a two-harmonic fit to the Gaia RVS velocities. For the 106 ground-based epochs the mean residual is $-1.4$\,\kms\ and the rms is 6.1\,\kms; after removing the mean offset of each star and instrument, the rms is 5.0\,\kms. The mean offsets of individual stars have a spread of 9\,\kms.}
  \label{fig:folded_ground_residuals}
\end{figure*}

\renewcommand{\thefigure}{B\arabic{figure}}
\setcounter{figure}{0}
\renewcommand{\thetable}{B\arabic{table}}
\setcounter{table}{0}

% Input this file where the table should appear.
% The group keeps the smaller type and the column spacing inside this table.
\begin{landscape}
\section{Tables with high-probability Class III sources in the ALS III}
% High-probability Class III targets obtained from the criteria imposed in Sect. \ref{subsec_classIII_criterion} are listed in Tables \ref{tab_probs-m-reliable} and \ref{tab_probs-nm-reliable} for the massive and intermediate stars, respectively.
\begingroup
\footnotesize
\setlength{\tabcolsep}{3pt}
% longtable captions default to 4 inches, independent of the table width.
\setlength{\LTcapwidth}{\textwidth}
\begin{longtable}{@{}ll rr |c cc c c c c c c@{}}
\caption{Massive ALS III high-probability Class III sources (see Sect. \ref{subsec_classIII_criterion}) for a fixed 10$\Modot$ primary, including Class III probabilities compared against the main-sequence \citep[$p_{\text{MS}}$;][]{Janssens_et_al_2022} and blue-supergiant \citep[$p_{\text{BSG}}$;][]{Janssens_et_al_2023} curves, and relevant orbital parameters (including the bias-corrected parallax $\varpi_{\text{corr}}$). Uncertainties on the probabilities can be found in the online tables.}
\label{tab_probs-m-reliable}
\\
\toprule
Gaia DR4 & Gaia DR3 & $G$ & $N_{\mathrm{obs}}$ & $\mathcal{A}_{10}$ & $p_{\mathrm{MS}}$ & $p_{\mathrm{BSG}}$ & $P$ [d] & $\varpi_{\text{corr}}$ [mas] & $\alpha_0$ [mas] & $e$ & $i$ [deg] & NSS \\
\endfirsthead
\toprule
Gaia DR4 & Gaia DR3 & $G$ & $N_{\mathrm{obs}}$ & $\mathcal{A}_{10}$ & $p_{\mathrm{MS}}$ & $p_{\mathrm{BSG}}$ & $P$ (d) & $\varpi_{\text{corr}}$ (mas) & $\alpha_0$ [mas] & $e$ & $i$ [deg] & NSS \\
\midrule
\endhead
\bottomrule
\endfoot
\midrule
\multicolumn{13}{@{}l}{\textit{Prime-Tier: $p_{\text{MS}},p_{\text{BSG}} > 0.98$ (21)}} \\
\midrule
278573060586130432 & 278573060586130432 & 11.68 & 473 & $0.75 \pm 0.11$ & 1.0000 & 0.9826 & $41.926 \pm 0.042$ & $0.281 \pm 0.012$ & $0.108 \pm 0.016$ & $0.37 \pm 0.17$ & $83.5 \pm 5.8$ & No \\
524183995230179968 & 524183995230179968 & 8.49 & 956 & $0.716 \pm 0.041$ & 1.0000 & 1.0000 & $198.11 \pm 0.49$ & $0.297 \pm 0.012$ & $0.305 \pm 0.012$ & $0.101 \pm 0.071$ & $82.5 \pm 2.2$ & No \\
3032042337401100800 & 3032042337401100800 & 11.50 & 842 & $1.30 \pm 0.25$ & 1.0000 & 0.9996 & $47.466 \pm 0.075$ & $0.259 \pm 0.020$ & $0.186 \pm 0.033$ & $0.72 \pm 0.18$ & $72.7 \pm 9.3$ & No \\
3044544918478333824 & 3044544918478333824 & 8.93 & 997 & $0.675 \pm 0.070$ & 1.0000 & 0.9988 & $1232 \pm 12$ & $0.133 \pm 0.013$ & $0.437 \pm 0.012$ & $0.141 \pm 0.056$ & $65.3 \pm 1.7$ & No \\
4052759148074224256 & 4052759148074224256 & 10.06 & 446 & $1.81 \pm 0.27$ & 1.0000 & 1.0000 & $16.8227 \pm 0.0069$ & $0.348 \pm 0.015$ & $0.174 \pm 0.025$ & $0.66 \pm 0.17$ & $52 \pm 10$ & O \\
4152476297066998784 & 4152476297066998784 & 13.91 & 638 & $1.32 \pm 0.20$ & 1.0000 & 1.0000 & $30.833 \pm 0.038$ & $0.351 \pm 0.018$ & $0.191 \pm 0.027$ & $0.36 \pm 0.21$ & $84.8 \pm 5.2$ & No \\
4184011836737423872 & 4184011836737423872 & 4.41 & 673 & $0.751 \pm 0.047$ & 1.0000 & 1.0000 & $137.75 \pm 0.30$ & $1.413 \pm 0.058$ & $1.194 \pm 0.057$ & $0.128 \pm 0.095$ & $132.6 \pm 5.1$ & No \\
4292005830153251456 & 4292005830153251456 & 11.90 & 716 & $0.777 \pm 0.063$ & 1.0000 & 1.0000 & $45.906 \pm 0.030$ & $0.399 \pm 0.012$ & $0.168 \pm 0.013$ & $0.50 \pm 0.12$ & $92.1 \pm 3.2$ & No \\
5310275716308939264 & 5310275716308939264 & 9.85 & 791 & $0.722 \pm 0.043$ & 1.0000 & 1.0000 & $80.10 \pm 0.10$ & $0.3035 \pm 0.0099$ & $0.1718 \pm 0.0085$ & $0.17 \pm 0.10$ & $70.0 \pm 3.9$ & No \\
5336959523457775232 & 5336959523457775232 & 10.26 & 771 & $0.571 \pm 0.028$ & 1.0000 & 0.9846 & $126.11 \pm 0.16$ & $0.388 \pm 0.011$ & $0.2353 \pm 0.0096$ & $0.056 \pm 0.048$ & $41.3 \pm 4.4$ & No \\
5337737286200698496 & 5337737286200698496 & 12.67 & 865 & $0.629 \pm 0.055$ & 1.0000 & 0.9902 & $173.43 \pm 0.42$ & $0.1339 \pm 0.0091$ & $0.1105 \pm 0.0061$ & $0.090 \pm 0.075$ & $34.5 \pm 8.6$ & No \\
5338239591211697024 & 5338239591211697024 & 11.79 & 788 & $2.26 \pm 0.25$ & 1.0000 & 1.0000 & $90.049 \pm 0.069$ & $0.231 \pm 0.012$ & $0.443 \pm 0.044$ & $0.704 \pm 0.066$ & $86.4 \pm 1.7$ & No \\
5542548715887064192 & 5542548715887064192 & 10.06 & 908 & $0.724 \pm 0.076$ & 1.0000 & 0.9984 & $32.485 \pm 0.024$ & $0.337 \pm 0.011$ & $0.105 \pm 0.010$ & $0.24 \pm 0.14$ & $83.7 \pm 5.1$ & No \\
5595134435725946752 & 5595134435725946752 & 11.14 & 1003 & $0.759 \pm 0.074$ & 1.0000 & 1.0000 & $231.18 \pm 0.70$ & $0.132 \pm 0.011$ & $0.1587 \pm 0.0085$ & $0.088 \pm 0.081$ & $113.0 \pm 3.4$ & No \\
5596083868330026624 & 5596083868330026624 & 11.31 & 961 & $0.653 \pm 0.065$ & 1.0000 & 0.9856 & $57.899 \pm 0.073$ & $0.294 \pm 0.011$ & $0.121 \pm 0.011$ & $0.28 \pm 0.16$ & $77.8 \pm 3.9$ & No \\
5862687847239217280 & 5862687847239217280 & 11.33 & 936 & $0.696 \pm 0.060$ & 1.0000 & 0.9998 & $147.50 \pm 0.32$ & $0.175 \pm 0.010$ & $0.1437 \pm 0.0089$ & $0.107 \pm 0.086$ & $45.6 \pm 6.5$ & No \\
5934353362299538304 & 5934353362299538304 & 10.77 & 509 & $1.88 \pm 0.33$ & 1.0000 & 1.0000 & $15.542 \pm 0.010$ & $0.524 \pm 0.019$ & $0.259 \pm 0.045$ & $0.56 \pm 0.16$ & $108.8 \pm 4.7$ & No \\
5940106758703255168 & 5940106758703255168 & 14.02 & 529 & $3.70 \pm 0.92$ & 1.0000 & 1.0000 & $54.750 \pm 0.090$ & $0.187 \pm 0.031$ & $0.420 \pm 0.078$ & $0.59 \pm 0.23$ & $114.3 \pm 6.5$ & No \\
5969696540745284608 & 5969696540745284608 & 9.02 & 593 & $1.14 \pm 0.12$ & 1.0000 & 1.0000 & $10.2680 \pm 0.0029$ & $0.774 \pm 0.014$ & $0.175 \pm 0.019$ & $0.35 \pm 0.17$ & $91.7 \pm 3.7$ & No \\
5972520571950262656 & 5972520571950262656 & 10.24 & 459 & $1.47 \pm 0.18$ & 1.0000 & 1.0000 & $17.4524 \pm 0.0093$ & $0.438 \pm 0.018$ & $0.183 \pm 0.021$ & $0.28 \pm 0.17$ & $116.8 \pm 5.1$ & No \\
6057356140408487808 & 6057356140408487808 & 8.44 & 596 & $2.39 \pm 0.32$ & 1.0000 & 1.0000 & $11.5558 \pm 0.0057$ & $0.450 \pm 0.020$ & $0.232 \pm 0.029$ & $0.23 \pm 0.21$ & $106.1 \pm 5.7$ & No \\
\midrule
\multicolumn{13}{@{}l}{\textit{Second-Tier: $p_{\text{MS}} > 0.98$ (33)}} \\
\midrule
2059915969321204736 & 2059915969321204736 & 8.13 & 799 & $0.468 \pm 0.028$ & 1.0000 & 0.0524 & $56.815 \pm 0.041$ & $0.927 \pm 0.013$ & $0.270 \pm 0.016$ & $0.267 \pm 0.092$ & $70.2 \pm 3.5$ & O \\
2068434332539101056 & 2068434332539101056 & 13.75 & 837 & $0.585 \pm 0.038$ & 1.0000 & 0.9758 & $124.35 \pm 0.22$ & $0.563 \pm 0.018$ & $0.346 \pm 0.020$ & $0.074 \pm 0.076$ & $132.7 \pm 5.0$ & No \\
4069167881581956864 & 4069167881581956864 & 10.59 & 549 & $0.577 \pm 0.045$ & 1.0000 & 0.9454 & $1209 \pm 11$ & $0.326 \pm 0.024$ & $0.901 \pm 0.024$ & $0.401 \pm 0.037$ & $135.6 \pm 2.7$ & No \\
4156611968305726592 & 4156611968305726592 & 10.88 & 562 & $0.531 \pm 0.050$ & 1.0000 & 0.6350 & $43.542 \pm 0.065$ & $0.475 \pm 0.012$ & $0.132 \pm 0.012$ & $0.15 \pm 0.13$ & $107.1 \pm 4.1$ & S \\
5254269617668289664 & 5254269617668289664 & 8.36 & 798 & $0.433 \pm 0.018$ & 1.0000 & 0.0000 & $1086.8 \pm 4.6$ & $0.411 \pm 0.012$ & $0.794 \pm 0.022$ & $0.603 \pm 0.028$ & $118.1 \pm 1.4$ & O \\
5328331174685168384 & 5328331174685168384 & 10.90 & 790 & $0.560 \pm 0.031$ & 1.0000 & 0.9338 & $79.452 \pm 0.071$ & $0.4161 \pm 0.0094$ & $0.1816 \pm 0.0092$ & $0.16 \pm 0.11$ & $67.9 \pm 3.3$ & O \\
5336782399021286784 & 5336782399021286784 & 8.78 & 749 & $0.556 \pm 0.026$ & 1.0000 & 0.9578 & $70.079 \pm 0.050$ & $0.678 \pm 0.011$ & $0.270 \pm 0.012$ & $0.112 \pm 0.080$ & $102.2 \pm 2.1$ & O \\
5522102060223526528 & 5522102060223526528 & 11.87 & 840 & $0.492 \pm 0.025$ & 1.0000 & 0.2014 & $549.0 \pm 1.1$ & $0.2143 \pm 0.0086$ & $0.2982 \pm 0.0092$ & $0.494 \pm 0.032$ & $32.8 \pm 3.1$ & O \\
5540702292262107776 & 5540702292262107776 & 9.13 & 885 & $0.478 \pm 0.012$ & 1.0000 & 0.0016 & $1637 \pm 13$ & $0.450 \pm 0.010$ & $1.2590 \pm 0.0098$ & $0.074 \pm 0.018$ & $60.27 \pm 0.65$ & O \\
5818874988883127552 & 5818874988883127552 & 9.49 & 1063 & $0.514 \pm 0.024$ & 1.0000 & 0.4998 & $88.186 \pm 0.063$ & $0.503 \pm 0.010$ & $0.2158 \pm 0.0091$ & $0.014 \pm 0.040$ & $130.3 \pm 3.0$ & OS \\
5862079439334962432 & 5862079439334962432 & 8.52 & 1049 & $0.446 \pm 0.019$ & 1.0000 & 0.0000 & $208.65 \pm 0.45$ & $0.445 \pm 0.011$ & $0.2949 \pm 0.0097$ & $0.230 \pm 0.066$ & $88.9 \pm 2.0$ & No \\
5863473757493410688 & 5863473757493410688 & 7.90 & 918 & $0.467 \pm 0.029$ & 1.0000 & 0.0640 & $399.3 \pm 1.5$ & $0.528 \pm 0.017$ & $0.565 \pm 0.031$ & $0.569 \pm 0.051$ & $82.6 \pm 1.7$ & O \\
5972109698222225920 & 5972109698222225920 & 8.67 & 580 & $0.597 \pm 0.053$ & 1.0000 & 0.9584 & $426.4 \pm 3.2$ & $0.322 \pm 0.026$ & $0.459 \pm 0.016$ & $0.227 \pm 0.055$ & $60.9 \pm 2.4$ & No \\
6055508685966304896 & 6055508685966304896 & 8.13 & 899 & $0.458 \pm 0.018$ & 1.0000 & 0.0020 & $312.51 \pm 0.71$ & $0.495 \pm 0.014$ & $0.440 \pm 0.012$ & $0.058 \pm 0.042$ & $99.1 \pm 1.7$ & O \\
6056780030664340736 & 6056780030664340736 & 6.70 & 1022 & $0.487 \pm 0.019$ & 1.0000 & 0.0932 & $200.61 \pm 0.26$ & $0.514 \pm 0.014$ & $0.362 \pm 0.011$ & $0.099 \pm 0.049$ & $27.9 \pm 5.1$ & O \\
5864832479081358592 & 5864832479081358592 & 8.82 & 971 & $0.434 \pm 0.026$ & 0.9998 & 0.0056 & $1514 \pm 25$ & $0.224 \pm 0.012$ & $0.541 \pm 0.013$ & $0.022 \pm 0.023$ & $50.1 \pm 1.7$ & OS \\
5942668762548396672 & 5942668762548396672 & 10.23 & 577 & $0.477 \pm 0.035$ & 0.9998 & 0.1610 & $118.96 \pm 0.23$ & $0.475 \pm 0.013$ & $0.231 \pm 0.016$ & $0.139 \pm 0.085$ & $118.2 \pm 3.1$ & OS \\
5884544931471259136 & 5884544931471259136 & 8.69 & 902 & $0.516 \pm 0.054$ & 0.9990 & 0.5136 & $54.560 \pm 0.062$ & $0.736 \pm 0.015$ & $0.230 \pm 0.023$ & $0.54 \pm 0.14$ & $99.7 \pm 4.4$ & No \\
5356014609739393280 & 5356014609739393280 & 9.69 & 776 & $0.472 \pm 0.041$ & 0.9984 & 0.1568 & $71.715 \pm 0.092$ & $0.341 \pm 0.010$ & $0.1172 \pm 0.0095$ & $0.26 \pm 0.12$ & $38.9 \pm 9.5$ & No \\
511164815483973888 & 511164815483973888 & 7.43 & 1479 & $0.87 \pm 0.18$ & 0.9982 & 0.9766 & $94.85 \pm 0.30$ & $0.372 \pm 0.025$ & $0.283 \pm 0.055$ & $0.60 \pm 0.20$ & $85.7 \pm 3.9$ & No \\
5337612324165433472 & 5337612324165433472 & 14.45 & 780 & $0.557 \pm 0.076$ & 0.9982 & 0.7190 & $584.3 \pm 5.3$ & $0.141 \pm 0.014$ & $0.231 \pm 0.023$ & $0.39 \pm 0.14$ & $112.8 \pm 4.3$ & No \\
5350445548988371456 & 5350445548988371456 & 10.13 & 706 & $0.81 \pm 0.16$ & 0.9976 & 0.9700 & $221.45 \pm 0.51$ & $0.275 \pm 0.011$ & $0.343 \pm 0.068$ & $0.75 \pm 0.10$ & $127.1 \pm 5.6$ & O \\
5953093885138073344 & 5953093885138073344 & 8.46 & 599 & $0.568 \pm 0.075$ & 0.9974 & 0.7716 & $53.087 \pm 0.034$ & $0.841 \pm 0.020$ & $0.285 \pm 0.037$ & $0.68 \pm 0.15$ & $88.4 \pm 5.3$ & S \\
4054551729917591680 & 4054551729917591680 & 9.96 & 414 & $0.485 \pm 0.052$ & 0.9946 & 0.2906 & $212.4 \pm 1.4$ & $0.439 \pm 0.016$ & $0.320 \pm 0.032$ & $0.62 \pm 0.13$ & $74.7 \pm 3.3$ & No \\
4066160236260317184 & 4066160236260317184 & 8.04 & 635 & $0.69 \pm 0.14$ & 0.9942 & 0.9100 & $14.907 \pm 0.010$ & $0.797 \pm 0.024$ & $0.141 \pm 0.028$ & $0.10 \pm 0.17$ & $92.3 \pm 8.0$ & No \\
4069469560083491712 & 4069469560083491712 & 5.69 & 387 & $0.418 \pm 0.026$ & 0.9942 & 0.0006 & $425.5 \pm 2.4$ & $0.825 \pm 0.040$ & $0.823 \pm 0.032$ & $0.312 \pm 0.098$ & $61.1 \pm 5.2$ & O \\
5952134045867897856 & 5952134045867897856 & 8.20 & 625 & $0.64 \pm 0.12$ & 0.9924 & 0.8608 & $24.513 \pm 0.033$ & $0.689 \pm 0.021$ & $0.156 \pm 0.028$ & $0.31 \pm 0.25$ & $66.9 \pm 6.5$ & No \\
4093968702062993664 & 4093968702062993664 & 5.28 & 535 & $0.430 \pm 0.030$ & 0.9922 & 0.0064 & $674.9 \pm 3.9$ & $0.795 \pm 0.043$ & $1.110 \pm 0.049$ & $0.151 \pm 0.078$ & $54.4 \pm 3.0$ & No \\
230628679959450240 & 230628679959450240 & 12.19 & 500 & $0.535 \pm 0.079$ & 0.9906 & 0.6174 & $87.17 \pm 0.28$ & $0.158 \pm 0.011$ & $0.0701 \pm 0.0092$ & $0.13 \pm 0.15$ & $50 \pm 13$ & S \\
5884531947814240128 & 5884531947814240128 & 11.40 & 833 & $0.554 \pm 0.089$ & 0.9890 & 0.6794 & $59.41 \pm 0.11$ & $0.383 \pm 0.016$ & $0.136 \pm 0.021$ & $0.44 \pm 0.20$ & $56.2 \pm 9.7$ & No \\
5337975437890183168 & 5337975437890183168 & 12.47 & 813 & $0.524 \pm 0.077$ & 0.9868 & 0.5570 & $166.33 \pm 0.63$ & $0.1264 \pm 0.0090$ & $0.084 \pm 0.011$ & $0.50 \pm 0.15$ & $64.3 \pm 6.9$ & No \\
5875067798390996224 & 5875067798390996224 & 9.47 & 1058 & $0.395 \pm 0.016$ & 0.9858 & 0.0000 & $145.46 \pm 0.20$ & $0.500 \pm 0.011$ & $0.2303 \pm 0.0079$ & $0.155 \pm 0.072$ & $131.2 \pm 3.1$ & O \\
3444013607560134016 & 3444013607560134016 & 10.05 & 717 & $0.557 \pm 0.097$ & 0.9832 & 0.6656 & $55.48 \pm 0.17$ & $0.296 \pm 0.014$ & $0.101 \pm 0.017$ & $0.33 \pm 0.22$ & $61.6 \pm 9.9$ & No \\
\midrule
\multicolumn{13}{@{}l}{\textit{Third-Tier: $p_{\text{MS}} > 0.95$ (11)}} \\
\midrule
2030519941852433664 & 2030519941852433664 & 11.16 & 936 & $0.431 \pm 0.039$ & 0.9776 & 0.0336 & $315.3 \pm 1.4$ & $0.164 \pm 0.011$ & $0.1379 \pm 0.0077$ & $0.182 \pm 0.088$ & $24 \pm 12$ & No \\
3430880353484849152 & 3430880353484849152 & 9.92 & 564 & $0.417 \pm 0.029$ & 0.9776 & 0.0020 & $579.5 \pm 3.5$ & $0.327 \pm 0.016$ & $0.399 \pm 0.020$ & $0.406 \pm 0.063$ & $19.6 \pm 9.6$ & O \\
459319268819837952 & 459319268819837952 & 9.72 & 960 & $0.430 \pm 0.038$ & 0.9700 & 0.0156 & $77.17 \pm 0.12$ & $0.448 \pm 0.014$ & $0.147 \pm 0.012$ & $0.31 \pm 0.11$ & $88.1 \pm 5.2$ & No \\
5940106758703247360 & 5940106758703247360 & 13.68 & 539 & $0.526 \pm 0.094$ & 0.9684 & 0.5466 & $196.63 \pm 0.85$ & $0.247 \pm 0.022$ & $0.186 \pm 0.029$ & $0.51 \pm 0.18$ & $154 \pm 21$ & No \\
5940491385980774528 & 5940491385980774528 & 13.54 & 628 & $0.54 \pm 0.10$ & 0.9680 & 0.6140 & $69.23 \pm 0.21$ & $0.247 \pm 0.015$ & $0.095 \pm 0.017$ & $0.51 \pm 0.22$ & $136 \pm 15$ & No \\
5240104437543186560 & 5240104437543186560 & 7.65 & 684 & $0.55 \pm 0.11$ & 0.9664 & 0.6522 & $66.84 \pm 0.13$ & $0.452 \pm 0.013$ & $0.174 \pm 0.033$ & $0.52 \pm 0.20$ & $114.1 \pm 6.3$ & S \\
2057949905056008960 & 2057949905056008960 & 9.66 & 845 & $0.439 \pm 0.044$ & 0.9636 & 0.0472 & $77.267 \pm 0.084$ & $0.523 \pm 0.014$ & $0.176 \pm 0.017$ & $0.394 \pm 0.094$ & $146 \pm 12$ & No \\
5933205918877758848 & 5933205918877758848 & 10.89 & 801 & $0.405 \pm 0.026$ & 0.9604 & 0.0002 & $591.6 \pm 3.4$ & $0.269 \pm 0.013$ & $0.323 \pm 0.013$ & $0.426 \pm 0.057$ & $153.0 \pm 6.3$ & O \\
5933283159537009152 & 5933283159537009152 & 9.20 & 871 & $0.508 \pm 0.083$ & 0.9586 & 0.4738 & $66.87 \pm 0.18$ & $0.227 \pm 0.012$ & $0.080 \pm 0.012$ & $0.07 \pm 0.17$ & $49 \pm 13$ & No \\
5351744480217772160 & 5351744480217772160 & 8.12 & 806 & $0.421 \pm 0.038$ & 0.9528 & 0.0068 & $142.15 \pm 0.52$ & $0.385 \pm 0.013$ & $0.186 \pm 0.015$ & $0.22 \pm 0.14$ & $48.9 \pm 6.5$ & No \\
3107405746279797504$^*$ & 3107405746279797504 & 11.60 & 684 & $0.430 \pm 0.045$ & 0.9498 & 0.0398 & $140.03 \pm 0.47$ & $0.236 \pm 0.013$ & $0.116 \pm 0.010$ & $0.33 \pm 0.16$ & $152 \pm 14$ & No \\
\end{longtable}
\endgroup
    \flushleft
    \begin{tablenotes}
      \small
      \item \textbf{Notes.} NSS legend: O = \texttt{Orbital}, OS = \texttt{AstroSpectroSB1}, S = \texttt{Spectroscopic}, E = \texttt{Eclipsing}, No = no NSS solution. A plus sign joins two solutions for the same source. N$_{\text{obs}}$ is the number of along-scan observations.\\
     $^{*}$ These systems have $p_{\text{MS}}$ within 1-$\sigma$.
    \end{tablenotes}
% \end{landscape}

\begingroup
\footnotesize
\setlength{\tabcolsep}{3pt}
% longtable captions default to 4 inches, independent of the table width.
\setlength{\LTcapwidth}{\textwidth}
\begin{longtable}{@{}ll rr |c cc c c c c c c@{}}
\caption{Same as Table \ref{tab_probs-m-reliable} but for the Intermediate ALS III stars. The NSS flags are defined in the notes of that table.}
\label{tab_probs-nm-reliable}\\
\toprule
Gaia DR4 & Gaia DR3 & $G$ & $N_{\mathrm{obs}}$ & $\mathcal{A}_{10}$ & $p_{\mathrm{MS}}$ & $p_{\mathrm{BSG}}$ & $P$ [d] & $\varpi_{\text{corr}}$ [mas] & $\alpha_0$ [mas] & $e$ & $i$ [deg] & NSS \\
\endfirsthead
\toprule
Gaia DR4 & Gaia DR3 & $G$ & $N_{\mathrm{obs}}$ & $\mathcal{A}_{10}$ & $p_{\mathrm{MS}}$ & $p_{\mathrm{BSG}}$ & $P$ (d) & $\varpi_{\text{corr}}$ (mas) & $\alpha_0$ [mas] & $e$ & $i$ [deg] & NSS \\
\midrule
\endhead
\bottomrule
\endfoot
\midrule
\multicolumn{13}{@{}l}{\textit{Prime-Tier: $p_{\text{MS}},p_{\text{BSG}} > 0.98$ (1)}} \\
\midrule
5886534467703123584 & 5886534467681951232 & 9.43 & 1368 & $2.61 \pm 0.36$ & 1.0000 & 1.0000 & $10.0730 \pm 0.0018$ & $1.535 \pm 0.056$ & $0.79 \pm 0.11$ & $0.69 \pm 0.15$ & $94.8 \pm 6.3$ & No \\
\end{longtable}
\endgroup
\end{landscape}

\renewcommand{\thefigure}{C\arabic{figure}}
\setcounter{figure}{0}
\renewcommand{\thetable}{C\arabic{table}}
\setcounter{table}{0}
% A&A: \input this file in an aa.cls document. Needs \usepackage{longtable,booktabs,array,pdflscape,xcolor}.
% Generated by make_vetting_table.py; stars commented out with '%' are hidden (uncomment to show).
\onecolumn
\begin{landscape}
\section{Tables with the rejected and remaining OB+BH candidates}
\footnotesize
\setlength{\tabcolsep}{2pt}
\setlength{\LTcapwidth}{\linewidth}
\begin{longtable}{@{}r >{\raggedright\arraybackslash}p{2.0cm} >{\raggedright\arraybackslash}p{1.9cm} r r r l l l l >{\raggedright\arraybackslash\hyphenpenalty=10000\exhyphenpenalty=10000}p{4.6cm}@{}}
\caption{High-probability Class III systems (see Sects. \ref{s:astrometric_solutions} and \ref{sec_AMRF_candidate_selection}) rejected by the vetting (44 of 67, Sect. \ref{sec_vetting_validation}).}\label{tab:vetting}\\
\toprule
DR3/DR4 ID & Name & SpT & $\mathrm{prob}_{10}$ & $\mathrm{prob}_{10}^{\rm SG}$ & $P_{\rm Gaia}$ & $P_{\rm spectro}$ & $P_{\rm phot}$ & Multiplicity & Ref. & Reason to reject \\*
 & & & & & (d) & (d) & (d) & & & \\
\midrule
\endfirsthead
\toprule
DR3/DR4 ID & Name & SpT & $\mathrm{prob}_{10}$ & $\mathrm{prob}_{10}^{\rm SG}$ & $P_{\rm Gaia}$ & $P_{\rm spectro}$ & $P_{\rm phot}$ & Multiplicity & Ref. & Reason to reject \\*
 & & & & & (d) & (d) & (d) & & & \\
\midrule
\endhead
\midrule \multicolumn{11}{r}{\emph{continued on next page}}\\
\endfoot
\bottomrule
\endlastfoot
230628679959450240 & LS V +41 2 & B5I & 0.9886 & 0.6064 & 87.2 & -- & 0.3805$^{T}$ & -- & -- & \mbox{Below the supergiant AMRF probability threshold} \\[10pt]
278573060586130432 & LS V +57 60 & B & 0.9998 & 0.9814 & 41.9 & -- & -- & -- & -- & \mbox{Potential contamination by neighboring sources}; \mbox{Gaia period below 55 d} \\[10pt]
459319268819837952 & BD+58 447 & B2 & 0.9698 & 0.0160 & 77.2 & -- & 2.63$^{T}$ & -- & -- & \mbox{RV scatter inconsistent with the astrometric orbit} \\[10pt]
511164815483973888 & HD 10756 & B8Iab & 0.9988 & 0.9790 & 94.9 & 5.879$^{\rm C}$$^{?}$ & -- & -- & -- & \mbox{RV scatter inconsistent with the astrometric orbit} \\[10pt]
524183995230179968 & BM Cas & A5Ia & 1.0000 & 1.0000 & 198.1 & 197.6$^{\rm C}$ & 98.78$^{G}$ & EB+SB1 (197.28\,d) & P1977 & \mbox{Eclipsing binary: luminous companion} \\[10pt]
2057949905056008960 & [NH52] 73 & OB & 0.9580 & 0.0568 & 77.3 & -- & -- & -- & -- & \mbox{RV scatter inconsistent with the astrometric orbit} \\[10pt]
2068434332539101056 & WR 142a & WC8 & 1.0000 & 0.9746 & 124.4 & {\it n/a} & -- & -- & -- & \mbox{Wolf--Rayet star (spectral type)} \\[10pt]
3032042337401100800 & TYC 5408-2920-1 & OB & 1.0000 & 0.9996 & 47.5 & -- & 0.5585$^{T}$ & -- & -- & \mbox{Gaia period below 55 d} \\[10pt]
3107405746279797504 & RJHA 58 & B2Ib & 0.9512 & 0.0400 & 140.0 & {\it n/a} & 0.4549$^{T}$ & -- & -- & \mbox{Below the supergiant AMRF probability threshold} \\[10pt]
3444013607560134016 & BD+30 1048 & OB- & 0.9806 & 0.6676 & 55.5 & -- & 2.437$^{T}$ & -- & -- & \mbox{RV scatter inconsistent with the astrometric orbit} \\[10pt]
4052759148074224256 & HD 315593 & B5 & 1.0000 & 1.0000 & 16.8 & -- & 0.7464$^{T}$ & -- & -- & \mbox{Gaia period below 55 d}; \mbox{RV scatter inconsistent with the astrometric orbit}; \mbox{Implied companion mass unphysical} \\[10pt]
4066160236260317184 & HD 165132 & O9.7V & 0.9918 & 0.9082 & 14.9 & -- & -- & -- & -- & \mbox{Gaia period below 55 d}; \mbox{RV scatter inconsistent with the astrometric orbit} \\[10pt]
4069167881581956864 & AS 268 & WN9h & 1.0000 & 0.9444 & 1209.3 & -- & -- & -- & -- & \mbox{Wolf--Rayet star (spectral type)} \\[10pt]
4069469560083491712 & HD 164402 & B0Ib & 0.9930 & 0.0006 & 425.5 & 424.1$^{\rm gnd}$ & -- & SB1 (425.6\,d) & SL1999 & \mbox{Below the supergiant AMRF probability threshold} \\[10pt]
4093968702062993664 & 15 Sgr & O9.7Iab\,$^{\rm G}$ & 0.9940 & 0.0074 & 674.9 & 675.4$^{\rm gnd}$ & -- & Interf. (673\,d) & this work & \mbox{Below the supergiant AMRF probability threshold}; \mbox{Luminous companion resolved by interferometry} \\[10pt]
4152476297066998784 & WR 115-1 & WN6o & 1.0000 & 1.0000 & 30.8 & -- & 2.693$^{T}$ & -- & -- & \mbox{Potential contamination by neighboring sources}; \mbox{Gaia period below 55 d}; \mbox{Wolf--Rayet star (spectral type)} \\[10pt]
4156611968305726592 & 2MASS J18294086-0837442 & OB:e:\,$^{\rm V}$ & 0.9992 & 0.6338 & 43.5 & {\it n/a} & 21.83$^{G}$ & -- & -- & \mbox{Gaia period below 55 d} \\[10pt]
4184011836737423872 & ups Sgr & B2Vp\_sh & 1.0000 & 1.0000 & 137.8 & 138$^{\rm gnd}$ & -- & EB+SB2 (137.934\,d) & KHY2006 & \mbox{Eclipsing and SB2: luminous companion} \\[10pt]
4292005830153251456 & GSC 00468-02245 & OB & 1.0000 & 1.0000 & 45.9 & -- & -- & -- & -- & \mbox{Potential contamination by neighboring sources}; \mbox{Gaia period below 55 d} \\[10pt]
5254269617668289664 & HD 93146A & O7V((f))z\,$^{\rm G}$ & 1.0000 & 0.0000 & 1086.8 & -- & 2.65$^{T}$ & SB2 (1131.4\,d) & MHC2017 & \mbox{SB2: companion lines detected} \\[10pt]
5336959523457775232 & HD 308395 & B2\,$^{\dagger}$ & 1.0000 & 0.9824 & 126.1 & -- & -- & -- & -- & \mbox{Potential contamination by neighboring sources} \\[10pt]
5337612324165433472 & WR 42c & WN5o & 0.9986 & 0.7242 & 584.3 & -- & 2.892$^{T}$ & -- & -- & \mbox{Wolf--Rayet star (spectral type)} \\[10pt]
5337975437890183168 & [W76b] BBII 31 & O6.5IV((f)) & 0.9864 & 0.5454 & 166.3 & -- & 1.165$^{T}$ & EB (12.997\,d) & MHL2023 & \mbox{Eclipsing binary: luminous companion} \\[10pt]
5338239591211697024 & TYC 8958-3381-1 & B\,$^{\rm V}$ & 1.0000 & 1.0000 & 90.0 & -- & 0.183$^{T}$ & -- & -- & \mbox{RV scatter inconsistent with the astrometric orbit}; \mbox{Implied companion mass unphysical} \\[10pt]
5542548715887064192 & CD-35 4659 & A2I & 1.0000 & 0.9974 & 32.5 & 13.66$^{\rm G}$ & -- & EB (32.51\,d) & VSX & \mbox{Eclipsing binary: luminous companion}; \mbox{Gaia period below 55 d}; \mbox{RV scatter inconsistent with the astrometric orbit} \\[10pt]
5595134435725946752 & CD-31 5070 & B0-B1II/III/V & 1.0000 & 1.0000 & 231.2 & -- & 0.5488$^{T}$ & -- & -- & \mbox{RV scatter inconsistent with the astrometric orbit} \\[10pt]
5715969084296043136 & LS 720 & OB+ & 1.0000 & 1.0000 & 42.0 & -- & -- & -- & -- & \mbox{Gaia period below 55 d}; \mbox{Implied companion mass unphysical} \\[10pt]
5818874988883127552 & HD 142677 & F2/3Ib & 1.0000 & 0.5160 & 88.2 & {\it n/a} & 44.07$^{G}$ & SB1 (88.252\,d) & GCA2023 & \mbox{Below the supergiant AMRF probability threshold} \\[10pt]
5863473757493410688 & HD 113422 & B1/2Ia/ab & 1.0000 & 0.0664 & 399.3 & 401.7$^{\rm C}$ & 2.817$^{T}$ & -- & -- & \mbox{Below the supergiant AMRF probability threshold} \\[10pt]
5884544931471259136 & HD 141926 & B2IIIn & 0.9976 & 0.5192 & 54.6 & -- & 0.9019$^{T}$ & -- & -- & \mbox{Gaia period below 55 d} \\[10pt]
5886534467681951232$^{\ast}$ & HD 134999 & B9IV & 1.0000 & 1.0000 & 10.1 & -- & -- & -- & -- & \mbox{Potential contamination by neighboring sources}; \mbox{Gaia period below 55 d}; \mbox{RV scatter inconsistent with the astrometric orbit}; \mbox{Implied companion mass unphysical} \\[10pt]
5933205918877758848 & LS 3515 & B0.5:Ia: & 0.9636 & 0.0000 & 591.6 & {\it n/a} & -- & -- & -- & \mbox{Below the supergiant AMRF probability threshold} \\[10pt]
5933283159537009152 & CPD-52 9243 & B3Ieq & 0.9620 & 0.4744 & 66.9 & 2.307:$^{\rm gnd}$$^{?}$ & 4.381$^{T}$ & -- & -- & \mbox{Below the supergiant AMRF probability threshold} \\[10pt]
5934353362299538304 & CD-51 10200 & OBe & 1.0000 & 1.0000 & 15.5 & {\it n/a} & -- & EB (1.12509\,d) & PCB2019 & \mbox{Eclipsing binary: luminous companion}; \mbox{Gaia period below 55 d}; \mbox{Implied companion mass unphysical} \\[10pt]
5940106758703247360 & Cl* Westerlund 1 W 2 & B2Ia & 0.9700 & 0.5512 & 196.6 & -- & -- & -- & -- & \mbox{Below the supergiant AMRF probability threshold} \\[10pt]
5940106758703255168 & Cl* Westerlund 1 W 23a & B2Ia+B:I? & 1.0000 & 1.0000 & 54.7 & -- & -- & SB1 (40.46\,d?) & RCN2022 & \mbox{Gaia period below 55 d}; \mbox{RV scatter inconsistent with the astrometric orbit}; \mbox{Implied companion mass unphysical} \\[10pt]
5940491385980774528 & PCG 11 & WN7h & 0.9642 & 0.6260 & 69.2 & -- & 2.917$^{T}$ & -- & -- & \mbox{Wolf--Rayet star (spectral type)} \\[10pt]
5952134045867897856 & HD 158864 & B2Ib/IIep & 0.9940 & 0.8636 & 24.5 & -- & 2.373$^{T}$ & -- & -- & \mbox{Below the supergiant AMRF probability threshold}; \mbox{Gaia period below 55 d} \\[10pt]
5953093885138073344 & HD 156103 & B2II & 0.9964 & 0.7714 & 53.1 & {\it n/a} & 0.9427$^{T}$ & -- & -- & \mbox{Gaia period below 55 d} \\[10pt]
5969696540745284608 & HD 152436 & B3II & 1.0000 & 1.0000 & 10.3 & -- & 2.395$^{T}$ & -- & -- & \mbox{Gaia period below 55 d}; \mbox{RV scatter inconsistent with the astrometric orbit} \\[10pt]
5972109698222225920 & HD 322956 & G0I & 1.0000 & 0.9574 & 426.4 & -- & -- & HB (427\,d) & SP2014 & \mbox{RV scatter inconsistent with the astrometric orbit} \\[10pt]
5972520571950262656 & CD-38 11837 & B1Ve & 1.0000 & 1.0000 & 17.5 & {\it n/a} & 0.743$^{T}$ & -- & -- & \mbox{Gaia period below 55 d} \\[10pt]
6056780030664340736 & HD 111990 & B1.5I+ & 1.0000 & 0.0946 & 200.6 & -- & -- & -- & -- & \mbox{Below the supergiant AMRF probability threshold} \\[10pt]
6057356140408487808 & HD 104567 & B1III & 1.0000 & 1.0000 & 11.6 & -- & 0.5768$^{T}$ & -- & -- & \mbox{Potential contamination by neighboring sources}; \mbox{Gaia period below 55 d}; \mbox{RV scatter inconsistent with the astrometric orbit}; \mbox{Implied companion mass unphysical} \\[10pt]
\end{longtable}
\clearpage
\begin{longtable}{@{}r >{\raggedright\arraybackslash}p{2.0cm} >{\raggedright\arraybackslash}p{1.9cm} r r r l l l l@{}}
\caption{OB+BH candidates that survive the vetting (23 of 67): no rejection criterion from Sect. \ref{sec_vetting_validation} applies.}\label{tab:vetting_ok}\\
\toprule
DR3/DR4 ID & Name & SpT & $\mathrm{prob}_{10}$ & $\mathrm{prob}_{10}^{\rm SG}$ & $P_{\rm Gaia}$ & $P_{\rm spectro}$ & $P_{\rm phot}$ & Multiplicity & Ref. \\*
 & & & & & (d) & (d) & (d) & & \\
\midrule
\endfirsthead
\toprule
DR3/DR4 ID & Name & SpT & $\mathrm{prob}_{10}$ & $\mathrm{prob}_{10}^{\rm SG}$ & $P_{\rm Gaia}$ & $P_{\rm spectro}$ & $P_{\rm phot}$ & Multiplicity & Ref. \\*
 & & & & & (d) & (d) & (d) & & \\
\midrule
\endhead
\midrule \multicolumn{10}{r}{\emph{continued on next page}}\\
\endfoot
\bottomrule
\endlastfoot
2030519941852433664 & LS II +30 9 & B & 0.9786 & 0.0286 & 315.3 & -- & -- & -- & -- \\[10pt]
2059915969321204736 & HD 190467 & B3e & 1.0000 & 0.0554 & 56.8 & 56.81$^{\rm gnd}$ & 1.88$^{T}$ & SB1 (56.847\,d) & RKC2025 \\[10pt]
3044544918478333824 & BD-13 1825 & Be & 1.0000 & 0.9984 & 1231.5 & 1102$^{\rm C}$ & 13.65$^{G}$ & -- & -- \\[10pt]
3430880353484849152 & BD+27 930 & B & 0.9796 & 0.0012 & 579.5 & {\it n/a} & 1.668$^{T}$ & -- & -- \\[10pt]
4054551729917591680 & TYC 7380-1046-1 & OB & 0.9946 & 0.2960 & 212.4 & -- & -- & -- & -- \\[10pt]
5240104437543186560 & HD 97522 & B0.5II\,$^{\dagger}$ & 0.9604 & 0.6510 & 66.8 & -- & -- & -- & -- \\[10pt]
5310275716308939264 & CD-54 2675 & OBe & 1.0000 & 1.0000 & 80.1 & {\it n/a} & -- & -- & -- \\[10pt]
5328331174685168384 & CD-48 4230 & OBe & 1.0000 & 0.9406 & 79.5 & {\it n/a} & 2.553$^{T}$ & -- & -- \\[10pt]
5336782399021286784 & V536 Car & B2.5Ib/II & 1.0000 & 0.9572 & 70.1 & -- & -- & -- & -- \\[10pt]
5337737286200698496 & SS 223 & B6I:e:\,$^{\rm V}$ & 1.0000 & 0.9906 & 173.4 & {\it n/a} & 0.6138$^{T}$ & -- & -- \\[10pt]
5350445548988371456 & CPD-58 2721 & OB+ & 0.9968 & 0.9640 & 221.4 & {\it n/a} & 0.5941$^{T}$ & SB1 (43\,d?) & JDH1987 \\[10pt]
5351744480217772160 & HD 90615 & B1II\,$^{\dagger}$ & 0.9522 & 0.0090 & 142.2 & 142.3$^{\rm C}$ & 3.018$^{T}$ & -- & -- \\[10pt]
5356014609739393280 & HD 300491 & B0 & 0.9988 & 0.1606 & 71.7 & -- & 2.292$^{T}$ & -- & -- \\[10pt]
5522102060223526528 & LS 1121 & OB+: & 1.0000 & 0.1994 & 549.0 & {\it n/a} & 0.82$^{T}$ & -- & -- \\[10pt]
5540702292262107776 & CD-38 4168 & O8.5III & 1.0000 & 0.0028 & 1637.4 & -- & 2.002$^{T}$ & -- & -- \\[10pt]
5596083868330026624 & CD-31 5365 & B:Ie: & 1.0000 & 0.9860 & 57.9 & 57.88$^{\rm G}$ & -- & SB1 (57.8468\,d) & GCA2023 \\[10pt]
5862079439334962432 & HD 113606 & O9.5III & 1.0000 & 0.0002 & 208.6 & 208.6$^{\rm C}$ & 1.529$^{T}$ & -- & -- \\[10pt]
5862687847239217280 & TYC 8996-1016-1 & OB+\,$^{\rm V}$ & 1.0000 & 0.9992 & 147.5 & {\it n/a} & -- & -- & -- \\[10pt]
5864832479081358592 & HD 116420 & F0II & 0.9994 & 0.0036 & 1514.1 & {\it n/a} & -- & -- & -- \\[10pt]
5875067798390996224 & CD-61 4751 & B2Ve & 0.9814 & 0.0000 & 145.5 & 5.302:$^{\rm G}$$^{?}$ & 2.766$^{T}$ & -- & -- \\[10pt]
5884531947814240128 & WRAY 15-1378 & OB+e\,$^{\rm V}$ & 0.9830 & 0.6762 & 59.4 & {\it n/a} & -- & -- & -- \\[10pt]
5942668762548396672 & HD 328678 & B3IV & 1.0000 & 0.1564 & 119.0 & {\it n/a} & -- & -- & -- \\[10pt]
6055508685966304896 & HD 110639 & B1II-III\,$^{\dagger}$ & 1.0000 & 0.0014 & 312.5 & 312.8$^{\rm C}$ & 1.559$^{T}$ & -- & -- \\[10pt]
\end{longtable}

\flushleft
\medskip\noindent\textbf{References} 
P1977: \citet{P1977},
RKC2025: \citet{RKC2025}, 
MHC2017: \citet{MHC2017},
GCA2023: \citet{GCA2023},
RCN2022: \citet{RCN2022},
KHY2006: \citet{KHY2006},
PCB2019: \citet{PCB2019},
MHL2023: \citet{MHL2023},
JDH1987: \citet{JDH1987},
SL1999: \citet{SL1999}.
\end{landscape}

\end{appendix}

\end{document}